\ifx\XeTeXrevision\undefined\ifx\directlua\undefined\pdfoutput=1\fi\fi
\PassOptionsToPackage{dvipsnames}{xcolor}
\documentclass{article}
\usepackage{iclr2027_conference,times}
\usepackage{float}
\usepackage[section]{placeins}

\usepackage[utf8]{inputenc}
\usepackage[T1]{fontenc}
\usepackage{amsmath,amssymb}
\usepackage{graphicx}
\usepackage{tikz}
\usetikzlibrary{arrows.meta}
\usepackage{booktabs}
\usepackage{longtable}
\usepackage{xcolor}
\usepackage{caption}
\usepackage{microtype}
\usepackage{hyperref}
\hypersetup{hidelinks}
\usepackage{url}

\newcommand{\papertablestyle}{\centering\footnotesize\setlength{\tabcolsep}{3pt}\renewcommand{\arraystretch}{1.0}}
\graphicspath{{figures/}}

\title{\raggedright Beyond Single Positives:\\ An Empirical Audit of Solution-Set \mbox{Adaptation} for Code Retrieval}

\author{Naman Chawla\textsuperscript{1},\quad Nipun Taneja\textsuperscript{2},\quad Chhavi Dhiman\textsuperscript{2}\thanks{Corresponding author.} \\[6pt]
\normalfont\textsuperscript{1}Bhagwan Parshuram Institute of Technology, Guru Gobind Singh Indraprastha University \\
\normalfont\phantom{\textsuperscript{1}}Delhi, India \quad \texttt{namanchawla2404@gmail.com} \\[4pt]
\normalfont\textsuperscript{2}Delhi Technological University, Delhi, India \\
\normalfont\phantom{\textsuperscript{2}}\texttt{nipuntaneja\_23ec140@dtu.ac.in}, \quad \texttt{chhavi.dhiman@dtu.ac.in}
}

\iclrfinalcopy
\begin{document}

\maketitle

\begin{abstract}
  Competitive-programming problems provide multiple accepted solutions and rejected submissions for the same task. We audit whether adapting code encoders with this solution-set supervision improves retrieval beyond a single-positive baseline and the original pretrained encoder without adaptation (the frozen encoder). We evaluate MPR-Hybrid (Multi-Positive Retrieval Hybrid), a training system that trains language-specific LoRA adapters with a Multi-Positive Pooled Contrastive (MPPC) loss, linking each problem query to multiple accepted solutions and sampled rejected submissions selected from candidate pools using submission verdicts and embedding similarity. We compare it with a single-positive in-batch contrastive-learning system trained with the InfoNCE loss, using the other examples in each batch as negatives on six encoder backbones, trained with CodeContests supervision and evaluated on its separate test set, with
  zero-shot CodeSearchNet transfer, a fixed pool of code candidates selected by keyword matching (BM25), including lexically similar incorrect distractors, to test retrieval when keyword overlap is misleading, and CodeXGLUE AdvTest. We also evaluate the original pretrained encoders without fine-tuning as frozen references on the available CodeContests and CodeSearchNet evaluations, to assess whether adaptation improves retrieval beyond the pretrained representation. The observed benefits vary across encoder backbones and evaluation
  protocols. On the fixed CodeContests official-test protocol for unseen problems, MPR-Hybrid has higher average scores for some backbones, but no result meets our two-metric confirmation rule for a MPR-Hybrid win. In zero-shot CodeSearchNet Java transfer, where candidate code almost never contains the query text, MPR-Hybrid beats the single-positive baseline on three of six backbones, but none improves on its frozen encoder under the same two-metric rule. On Python, every protocol with a MPR-Hybrid win also contains the query text verbatim in candidate documentation. Removing documentation and comments leaves two confirmed MPR-Hybrid gains over the single-positive baseline: i) one other confirmed win becomes a loss, one formerly inconclusive comparison becomes a loss, and ii) two confirmed wins become inconclusive. The audit shows how several apparent gains change interpretation under frozen-encoder comparisons and documentation removal, while identifying settings where gains over the single-positive baseline remain. The comparison evaluates complete adaptation systems and therefore does not
  independently isolate the effects of the loss function, candidate sampling, or which encoder layers receive the LoRA adapters.
  \end{abstract}

\section{Introduction}

Text-to-code retrieval typically treats a query and a single code item as a positive pair. In competitive programming, however, a problem may have multiple accepted submissions with different implementations, while the same problem may also have rejected submissions. CodeContests provides accepted and rejected examples with this structure~\citep{li2022competition}. This structure motivates training with multiple positives and negatives selected using submission verdicts. We audit whether this richer supervision improves retrieval. Beating another trained adapter alone does not establish improvement over the frozen pretrained encoder.

We evaluate MPR-Hybrid as a solution-set adaptation system, which trains language-specific LoRA adapters on prioritized candidate pools built from submission outcomes and uses a Multi-Positive Pooled Contrastive (MPPC) loss to associate each problem query with multiple accepted solutions while sampling rejected submissions. As the comparison baseline, a single-positive in-batch contrastive-learning system is trained with the InfoNCE loss, where the remaining examples in each batch provide negatives. This baseline closely follows the attention-targeted LoRA contrastive-training design used by LoRACode~\citep{chaturvedi2025loracode}. Within each language, both systems adapt the same pretrained backbone. The single-positive baseline targets attention projections, whereas MPR-Hybrid targets MLP projections except for CodeBERT C++. Recent controlled LoRA experiments motivate this MLP-targeted choice by finding that attention-only adaptation can underperform MLP-only or all-layer adaptation~\citep{schulman2025lorawithoutregret}. The MPR-Hybrid design draws on complementary embedding-training ideas: CoRNStack's curated contrastive data and mined hard negatives, CoCoHaNeRe's searchable memory bank for hard-negative retrieval, and Nomic Embed's reproducible contrastive-training recipe~\citep{suresh2025cornstack,effective2025hardnegative,nussbaum2025nomicembed}. We adapt these ideas to verdict-labeled solution sets by combining multiple accepted positives with tiered rejected candidates. This LoRA placement is one of several training configuration differences, so we evaluate the complete systems rather than attributing their difference to one loss term. Appendix Section~\ref{app:training} provides the full configuration, including the available trainable parameter counts for both setups.

Our evaluation protocol covers six model backbones, namely CodeBERT~\citep{feng2020codebert}, UniXcoder~\citep{guo2022unixcoder}, CodeSage-Small~\citep{codesagecard}, CodeRankEmbed~\citep{suresh2025cornstack}, Jina Embeddings v2 Base Code~\citep{jinacodecard}, and EmbeddingGemma 300M~\citep{embeddinggemmacard}. When the required data and official adapter pairs are available, both systems are tested on unseen CodeContests problems. The trained adapters are reused without additional training on CodeSearchNet~\citep{husain2019codesearchnet}, a general code-search benchmark, to ask whether training on competitive-programming data transfers to another code-search setting. For Python, two stress tests are added, i.e. a fixed set of code candidates chosen independently by keyword matching (BM25), and CodeXGLUE AdvTest~\citep{lu2021codexglue}, which compares clean code with masked identifiers' versions. For each comparison, both systems' scores and paired query-bootstrap confidence intervals for their difference are reported. We also evaluate the frozen pretrained encoders on CodeContests and CodeSearchNet to check whether either training system improves retrieval beyond the model before adaptation.

\textbf{RQ1.} Does adaptation using solution sets improve retrieval on general code-search benchmarks compared with the single-positive baseline and the frozen pretrained encoder?

\textbf{RQ2.} How consistently do the relative benefits hold on unseen problems, keyword-matched candidates, and identifier-obfuscated code?

\textbf{RQ3.} How do retrieval gains change when documentation and comments are removed from candidate code?

We investigate RQ3 on Python, comparing retrieval before and after removing documentation and comments.

The third question matters because a retrieval gain may reflect matching a query to candidate documentation rather than stronger code understanding. Every Python protocol in which MPR-Hybrid shows a confirmed win places the query text verbatim inside candidate code for most or all evaluation queries, while held-out CodeContests shows no confirmed MPR-Hybrid win and CodeSearchNet Java, which has almost no query containment, gives mixed results.
 Stripping documentation and comments from the candidate code with an AST-verified transform changes four of the six outcomes in a direction that is less favorable to MPR-Hybrid, turning one confirmed win into a confirmed loss, turning one inconclusive difference into a confirmed loss, and removing two other confirmed wins, while two confirmed gains remain. After removing documentation and comments, both adapted systems score close to the frozen encoder for CodeSage-Small, CodeRankEmbed, Jina v2 Code, and EmbeddingGemma. For these backbones, the scores indicate little change from adaptation. Our contributions are a six-backbone audit of solution-set adaptation, comparisons that distinguish gains over another adapter from gains over frozen encoders, and a documentation-removal analysis that tests the stability of Python transfer findings. MPR-Hybrid provides the training construction examined in this study.

\section{Related Work}

Pretrained code encoders provide a common starting point for code retrieval. CodeBERT~\citep{feng2020codebert} and UniXcoder~\citep{guo2022unixcoder} learn shared representations of code and natural-language descriptions. LoRA~\citep{hu2022lora} adapts such encoders by training small low-rank updates while keeping the base weights fixed. LoRACode~\citep{chaturvedi2025loracode} applies this approach to code retrieval with language-specific adapters and in-batch contrastive training. Our setting follows this adapter-based retrieval pattern but changes the supervision: each query can have several accepted solutions and rejected submissions.

Contrastive-learning work has also improved retrieval by changing the training data and the negative examples. Supervised contrastive learning~\citep{khosla2020supervised} provides a general formulation for multiple positives. CoRNStack~\citep{suresh2025cornstack} studies curated contrastive data and mined hard negatives, while Fan et al.~\citep{effective2025hardnegative} examine hard-negative mining for code search. OASIS~\citep{gao2025oasis} adds ordering information to the training signal, and Nomic Embed~\citep{nussbaum2025nomicembed} describes a reproducible contrastive-training recipe. These studies motivate our use of multiple accepted solutions and selected negative examples. We examine this combination using CodeContests submission outcomes and evaluate how its retrieval performance changes across backbones and evaluation settings.

Code-retrieval benchmarks differ in task structure and difficulty. CodeSearchNet~\citep{husain2019codesearchnet} and CoSQA~\citep{huang2021cosqa} provide text-to-code pairs, while CoSQA+~\citep{gong2024cosqaplus} adds multiple choices and XLCoST~\citep{zhu2022xlcost} supports cross-lingual code search. CoIR~\citep{li2025coir} broadens evaluation across code-information-retrieval tasks. More targeted tests include the identifier-obfuscation setting in CodeXGLUE AdvTest~\citep{lu2021codexglue}, the adversarial C/C++ benchmark CLARC~\citep{wang2026clarc}, the multitask benchmark and explicit distractor construction in CoREB~\citep{xue2026coreb}, and the lexical BM25 baseline~\citep{robertson2009bm25}. CodeContests, introduced for competition-level code generation~\citep{li2022competition}, supplies accepted and rejected submissions for the same problem. The existing retrieval benchmarks above generally do not combine multiple accepted implementations with submission-verdict labels for one competitive-programming problem. Our study uses this structure to train the adapters and then tests both in-domain retrieval and transfer to general code search.

\section{Method}
\label{sec:method}

\subsection{CodeContests data and negative sampling}

For a natural-language problem $q$, CodeContests provides each submission with a problem identifier ($p_{\mathrm{id}}$), programming language identifier ($l_{\mathrm{id}}$), solution identifier ($s_{\mathrm{id}}$), and verdict~\citep{li2022competition}. We construct separate language-specific training examples for each programming language. Accepted submissions for a given problem and language form the positive set $P(q)$ while rejected submissions provide the negative candidate pool from which the training negative set $N(q)$ is sampled. CodeContests provides separate training, validation, and test partitions, which we use for training, checkpoint selection, and final evaluation, respectively.

\subsubsection{Offline metadata and candidate-pool construction}
Before training, we prepare separate metadata for the training and validation partitions. These saved indexes link each problem and language to accepted solutions, rejected submissions, and eligible candidates from other problems. Training reads these indexes instead of repeating corpus-wide searches at each update. Appendix Section~\ref{app:metadata} gives the construction steps and saved records.

\subsubsection{Tiered negative sampling}

For the MPR-Hybrid system, the tiered sampler reads the indexed candidate pools prepared in the preceding metadata step. It then draws negatives from three tiers: Tier 1 uses rejected submissions for the same problem in the target language. Tier 2 uses rejected submissions for different problems in that language selected by a query-embedding similarity band. Tier 3 uses rejected submissions for the same problem in another supported language. The offline Tier-2 cache keeps up to 50 different problem candidates whose query-embedding similarity is at least 0.30 and below 0.90. These lower and upper bounds define candidate eligibility, not algorithmic equivalence. Each training group contains five positives and ten negatives where the sampler fills ten negative slots in Tier-1, Tier-2, then Tier-3 order. The observed tier distribution in Appendix Section~\ref{app:tier-use} shows that Tier 3 candidates were available but not selected in these runs, possibly because the relatively broad similarity band and Tier 2 pool of up to 50 candidates allowed the earlier tiers to fill all negative slots, so the aggregate results cannot identify any tier's causal contribution.

\subsection{Memory-bank retrieval and refresh}

Following CoCoHaNeRe's use of a KNN-searchable memory bank for hard-negative retrieval~\citep{effective2025hardnegative}, we organize the cached candidate embeddings as a memory bank and use candidate similarity to weight the sampling. A temperature schedule controls how strongly the sampler favors more similar candidates during training.
The memory bank first encodes a candidate when it is needed. After each MPR-Hybrid forward pass, the bank replaces the stored embeddings of the selected candidates with embeddings computed by the current model. Other entries retain their previous embeddings until they are selected again.

\subsection{MPPC objective and single-positive baseline}

\subsubsection{MPPC objective}

Each MPR-Hybrid training group consists of one problem query, five accepted solutions, and ten sampled rejected solutions. Let $s(q,c)$ denote the cosine similarity between normalized query and code embeddings, and let $\tau$ be the loss temperature. MPR-Hybrid uses $\tau=0.05$. The group loss assigns probability mass to the accepted solution set:
\begin{equation}
\mathcal{L}_{\mathrm{MPPC}}(q) = -\log\frac{\sum_{p\in P(q)}\exp(s(q,p)/\tau)}{\sum_{p\in P(q)}\exp(s(q,p)/\tau)+\sum_{n\in N(q)}\exp(s(q,n)/\tau)}.
\label{eq:mppc-loss}
\end{equation}
This is the multi-positive supervised-contrastive objective of \citet{khosla2020supervised} applied to one CodeContests group: the five accepted solutions are positives and the ten sampled rejected solutions are negatives. The standard form averages the five positive terms by $1/|P(q)|$. Because $|P(q)|=5$ is fixed here, omitting that factor changes each group loss by the constant $-\log 5$ but leaves its gradients unchanged.

\subsubsection{Single-positive in-batch contrastive baseline}

We use a single-positive in-batch contrastive-learning baseline that optimizes the InfoNCE loss to test whether MPR-Hybrid's multiple accepted solutions and selected rejected candidates improve retrieval beyond this standard setup. The baseline samples 128 distinct eligible problem queries and pairs each query with one randomly selected accepted solution in the target language. Each paired solution is the only positive for its query, while the other 127 paired solutions in the same logical batch are negatives. Unlike MPR-Hybrid, this baseline does not use rejected submissions, tiered candidate pools, or memory-bank mining. The encoder normalizes every query and code embedding to unit length, so the $128\times128$ score matrix contains cosine similarities divided by the temperature $\tau=0.2$. The model minimizes the InfoNCE cross-entropy loss~\citep{oord2018representation} by selecting the matching diagonal pair for each query.

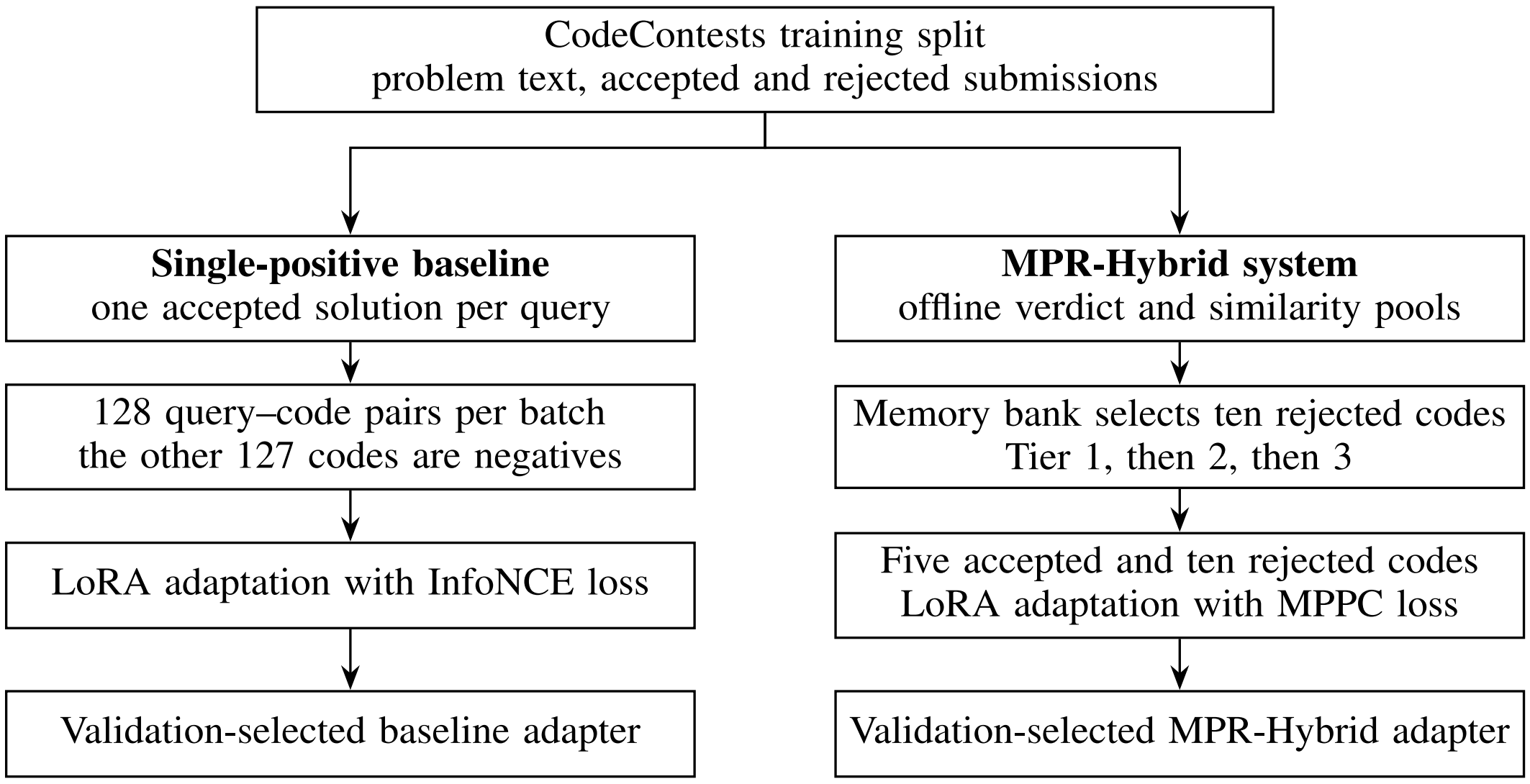
\begin{figure}[H]
\centering
\resizebox{\linewidth}{!}{%
\begin{tikzpicture}[
  box/.style={draw=black, text=black, line width=.55pt,
    align=center, text width=5.35cm, minimum height=.69cm,
    inner sep=3pt, font=\footnotesize},
  flow/.style={draw=black, -{Stealth[length=2mm]}, line width=.55pt}
]
\node[box, text width=8cm] (data) at (0,0)
  {CodeContests training split\\problem text, accepted and rejected submissions};

\node[box] (basepairs) at (-3.35,-1.85)
  {\textbf{Single-positive baseline}\\one accepted solution per query};
\node[box] (hybridpool) at (3.35,-1.85)
  {\textbf{MPR-Hybrid system}\\offline verdict and similarity pools};
\node[box] (baseneg) at (-3.35,-3.05)
  {128 query--code pairs per batch\\the other 127 codes are negatives};
\node[box] (hybridneg) at (3.35,-3.05)
  {Memory bank selects ten rejected codes\\Tier 1, then 2, then 3};
\node[box] (basetrain) at (-3.35,-4.25)
  {LoRA adaptation with InfoNCE loss};
\node[box] (hybridtrain) at (3.35,-4.25)
  {Five accepted and ten rejected codes\\LoRA adaptation with MPPC loss};
\node[box] (baseout) at (-3.35,-5.45)
  {Validation-selected baseline adapter};
\node[box] (hybridout) at (3.35,-5.45)
  {Validation-selected MPR-Hybrid adapter};

\draw[flow] (data.south) -- ++(0,-.28) -| (basepairs.north);
\draw[flow] (data.south) -- ++(0,-.28) -| (hybridpool.north);
\draw[flow] (basepairs) -- (baseneg);
\draw[flow] (baseneg) -- (basetrain);
\draw[flow] (basetrain) -- (baseout);
\draw[flow] (hybridpool) -- (hybridneg);
\draw[flow] (hybridneg) -- (hybridtrain);
\draw[flow] (hybridtrain) -- (hybridout);
\end{tikzpicture}%
}
\caption{Training paths. Both use LoRA on a frozen encoder. MPR-Hybrid selects tiered negatives with a memory bank and refreshes embeddings of mined candidates.}
\label{fig:training-workflow}
\end{figure}

Together, these steps define two training paths from CodeContests: i) a single-positive baseline using in-batch negatives, and ii) MPR-Hybrid using five accepted solutions with selected rejected submissions. Figure~\ref{fig:training-workflow} shows how both paths lead to LoRA adapters selected on validation data.

\subsection{Evaluation protocols and scope}
\label{sec:evaluation-protocols}

We use four evaluations to test retrieval on unseen contest problems, transfer to general code search, and sensitivity to difficult candidates or renamed identifiers. Both adapted systems rank the same candidates in each comparison.

\textbf{CodeContests official test.} Queries describe problems absent from training and validation. Each fixed candidate set contains every accepted solution to the query problem and exactly ten sampled same-language solutions from other problems. This tests whether the encoder retrieves solutions to the correct problem. It does not directly test whether it can distinguish accepted from rejected submissions to that same unseen problem. The pools contain a median of roughly 87 accepted solutions for C++, 70 for Java, and 78.50 for Python against ten negatives. With so many positives, uniformly random rankings already score 0.93, 0.77, and 0.80 MRR@10, respectively. The small test split and ten cross-problem negatives per pool also limit evaluation diversity.

\textbf{CodeSearchNet zero-shot transfer.} We apply the CodeContests-selected adapters to Java and Python code search without further training on CodeSearchNet~\citep{husain2019codesearchnet}. Each query is a natural-language description with one labeled matching code item. This tests whether learning from competitive-programming solutions helps retrieve code in a different setting. Frozen encoders provide a reference for performance before adaptation.

\textbf{BM25 candidate pools.} For each Python query, the encoder ranks one labeled positive and 100 distractors in a fixed pool constructed using keyword matching (BM25). Lexically similar distractors test retrieval when keyword overlap alone may be misleading. We compare the original code with code whose identifiers are masked, keeping candidate identities and relevance labels fixed.

\textbf{CodeXGLUE AdvTest.} This separate Python stress test compares retrieval on aligned original and identifier-obfuscated code~\citep{lu2021codexglue}. It tests sensitivity to identifier names while retaining the same examples across the two conditions. We use only examples shared by the clean and obfuscated sources, so scores describe this aligned subset.

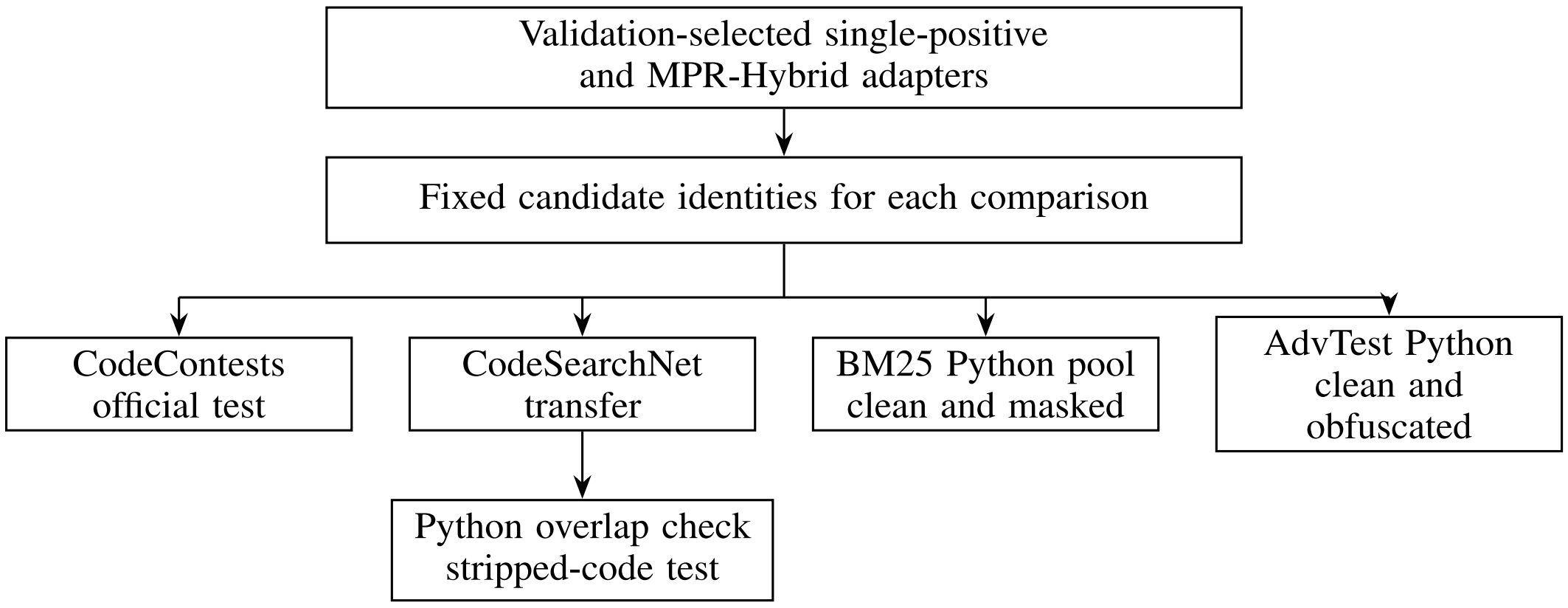
\begin{figure}[H]
\centering
\resizebox{\linewidth}{!}{%
\begin{tikzpicture}[
  box/.style={draw=black, text=black, line width=.55pt,
    align=center, text width=2.7cm, minimum height=.72cm,
    inner sep=3pt, font=\footnotesize},
  flow/.style={draw=black, -{Stealth[length=2mm]}, line width=.55pt}
]
\node[box, text width=7.5cm] (adapters) at (0,0)
  {Validation-selected single-positive and MPR-Hybrid adapters};
\node[box, text width=7.5cm] (pool) at (0,-1.2)
  {Fixed candidate identities for each comparison};
\node[box] (cc) at (-5.1,-2.75)
  {CodeContests\\official test};
\node[box] (csn) at (-1.7,-2.75)
  {CodeSearchNet\\transfer};
\node[box] (bm25) at (1.7,-2.75)
  {BM25 Python pool\\clean and masked};
\node[box] (adv) at (5.1,-2.75)
  {AdvTest Python\\clean and obfuscated};
\node[box, text width=3cm] (audit) at (-1.7,-4.15)
  {Python overlap check\\stripped-code test};
\draw[flow] (adapters) -- (pool);
\draw[draw=black,line width=.55pt] (pool.south) -- (0,-2.02);
\draw[draw=black,line width=.55pt] (-5.1,-2.02) -- (5.1,-2.02);
\draw[flow] (-5.1,-2.02) -- (cc.north);
\draw[flow] (-1.7,-2.02) -- (csn.north);
\draw[flow] (1.7,-2.02) -- (bm25.north);
\draw[flow] (5.1,-2.02) -- (adv.north);
\draw[flow] (csn) -- (audit);
\end{tikzpicture}%
}
\caption{Evaluation paths for the locked adapters, with an additional documentation check on CodeSearchNet Python.}
\label{fig:evaluation-workflow}
\end{figure}

CodeContests can contain several relevant solutions per query. The other evaluations provide one labeled relevant code item per query, and the remaining candidates are treated as negatives when computing scores. We additionally remove documentation and comments from CodeSearchNet Python candidates to test how those text fields affect the measured gains. Figure~\ref{fig:evaluation-workflow} summarizes the evaluations and this documentation check.

\section{Experiments}
\label{sec:experiments}

We compare validation-selected MPR-Hybrid adapters with those from a single-positive in-batch baseline trained with the InfoNCE loss. Both use CodeContests training across six backbones, with separate C++, Java, and Python adapters where available. Both systems use the same fixed candidates within each evaluation. Appendix Section~\ref{app:training} gives the run settings and evaluation-set sizes. We assess retrieval by ranking code for each query: MRR@10 rewards placing the first relevant result high in the top ten, while nDCG@10 scores the positions of all known relevant results. For each evaluation, we subtract the single-positive baseline's score from the MPR-Hybrid score on the same queries. We estimate uncertainty in that difference by resampling the same queries for both systems 10,000 times (paired bootstrap, seed 42) to obtain 95\% confidence intervals for both metrics. An MPR-Hybrid win requires both intervals entirely above zero, while a loss requires both entirely below zero. All other results are inconclusive. The appendix places absolute scores and paired intervals with their corresponding experiments. Since each adapter was trained once, these intervals reflect variation across evaluation queries, not training runs.

\subsection{CodeContests test results}

For the unseen-problem part of RQ2, Table~\ref{tab:codecontests} shows no confirmed MPR-Hybrid win. The comparisons meeting our two-metric rule are losses for CodeSage-Small and CodeRankEmbed on C++ and UniXcoder on Java. UniXcoder's C++ and Python MRR@10 intervals include zero, so their lower nDCG@10 scores alone do not establish losses under this rule. Several other Java nDCG@10 scores decline, but their MRR@10 intervals also include zero. CodeBERT's higher C++ score needs caution because both adapters score below the 0.93 MRR@10 reference for random ranking in pools with many accepted solutions but only ten negatives. Appendix Table~\ref{tab:app-cc-results} reports frozen and adapted scores in panels (a) and (b), with paired between-system intervals in panel (c).

\begin{table}[!htbp]
\papertablestyle

\caption{CodeContests test: MPR-Hybrid minus the single-positive baseline (MRR@10 / nDCG@10). Intervals are in Appendix Table~\ref{tab:app-cc-intervals}. A signed \ensuremath{\mathord{<}}0.001 denotes a nonzero magnitude below 0.001.}

\label{tab:codecontests}
\begin{tabular*}{\linewidth}{@{\extracolsep{\fill}}lrrr@{}}
\toprule
Backbone & C++ & Java & Python \\
\midrule
CodeBERT & $+0.03 / +0.04$ & $+0.02 / +0.02$ & $+0.01 / +0.01$ \\
UniXcoder & $-0.02 / -0.06$ & $-0.07 / -0.09$ & $-0.02 / -0.05$ \\
CodeSage-Small & $-0.04 / -0.03$ & $-0.02 / -0.04$ & $-0.006 / -0.01$ \\
CodeRankEmbed & $-0.03 / -0.03$ & $-0.01 / -0.03$ & $-0.002 / -0.01$ \\
Jina v2 Code & $+0.006 / +0.001$ & $-0.03 / -0.02$ & $-0.003 / -0.005$ \\
EmbeddingGemma & $+0.00 / -\mathord{<}0.001$ & $-0.004 / -0.003$ & $+0.005 / +0.005$ \\
\bottomrule
\end{tabular*}
\end{table}

\subsection{Zero-shot transfer to CodeSearchNet}

  The official CodeContests test asks how the adapters perform on
  new contest problems. RQ1 asks whether training on those problems helps when
  the task changes to general code search. We evaluate the adapters selected
  on CodeContests validation data on Java and Python CodeSearchNet without
  further training. CodeSearchNet has no C++ split, so this transfer test cannot
  include C++~\citep{husain2019codesearchnet}.
  Table~\ref{tab:transfer} compares MPR-Hybrid with the
  single-positive adapter of the same backbone. Within each language, both
  adapters rank the same CodeSearchNet candidates. In Python, MPR-Hybrid meets
  the two-metric criterion for a gain with CodeBERT, UniXcoder, CodeSage-Small,
  CodeRankEmbed, and Jina v2 Code. The Python EmbeddingGemma comparison is inconclusive because the confidence intervals for both metric differences include zero.
  In Java, MPR-Hybrid meets the same criterion for a gain with
  CodeSage-Small, CodeRankEmbed, and Jina v2 Code. It shows confirmed declines
  with CodeBERT and EmbeddingGemma, while UniXcoder remains
  inconclusive. CodeRankEmbed has the largest Java gain. For CodeBERT, both
  adapted systems have near-zero absolute Java scores
  (Appendix Table~\ref{tab:app-csn-results}).

  \begin{table}[!htbp]
\papertablestyle
  \caption{Zero-shot CodeSearchNet transfer. Each cell reports
  MPR-Hybrid minus the single-positive baseline in MRR@10 / nDCG@10.}
  \label{tab:transfer}
  \begin{tabular*}{\linewidth}{@{\extracolsep{\fill}}lrr@{}}
  \toprule
  Backbone & Java & Python \\
  \midrule
CodeBERT & $-0.002 / -0.003$ & $+0.05 / +0.06$ \\
UniXcoder & $+\mathord{<}0.001 / +0.003$ & $+0.02 / +0.02$ \\
CodeSage-Small & $+0.002 / +0.002$ & $+0.005 / +0.004$ \\
CodeRankEmbed & $+0.03 / +0.03$ & $+0.006 / +0.005$ \\
Jina v2 Code & $+0.01 / +0.01$ & $+0.002 / +0.002$ \\
EmbeddingGemma & $-0.002 / -0.002$ & $+\mathord{<}0.001 / +\mathord{<}0.001$ \\
  \bottomrule
  \end{tabular*}
  \end{table}
  To check whether either adapter improves on its original encoder,
  we also compare both adapters with the frozen encoder on the same Java and Python
  queries and candidate pools. The exploratory paired intervals in Appendix
  Tables~\ref{tab:app-csn-frozen-java} and~\ref{tab:app-csn-frozen-py} show no
  MPR-Hybrid gain over frozen on Java. On Python, MPR-Hybrid exceeds frozen for
  CodeBERT and UniXcoder. Its differences from frozen are tiny for the four
  newer backbones, with only CodeSage-Small's negative interval excluding zero.
  The single-positive baseline scores below frozen on both metrics in ten of
  the twelve Java and Python comparisons. Thus, several MPR-Hybrid gains over
  that baseline reflect the baseline's decline rather than an improvement over
  the pretrained encoder. These intervals measure variation across queries,
  not across training runs. Appendix Table~\ref{tab:app-csn-results}, panels (a) and (b),
  gives the absolute Java and Python scores, with paired differences in panel (c).

On CodeContests and CodeSearchNet, MPR-Hybrid scores for CodeSage-Small and CodeRankEmbed remain close to those of the frozen encoders. On CodeSearchNet, their advantages over the single-positive baseline largely reflect lower scores for that baseline, with little measured improvement over the pretrained encoders.

\subsection{BM25 hard-candidate retrieval and AdvTest robustness}

  For the keyword-matched part of RQ2, we test whether the Python adapters can retrieve the known
  positive from a pool of 101 code candidates. For each query, keyword matching
  (BM25) chooses 100 other candidates independently of either system, making
  shared words alone less useful for ranking~\citep{robertson2009bm25}. To test whether
  retrieval depends on code names, we compare the original pool with a version
  in which replaceable Python names are changed to neutral placeholders. Queries
  and candidate identities stay fixed, while comments and docstrings remain.
  On clean code, MPR-Hybrid shows
  confirmed gains over the single-positive baseline for five of six backbones.
  In the identifier-masked version of this same BM25 test, it retains
  confirmed gains for CodeBERT,
  CodeSage-Small, CodeRankEmbed, and Jina v2 Code, but UniXcoder changes to a
  confirmed loss. EmbeddingGemma remains inconclusive in both conditions.
  CodeRankEmbed's gain increases rather than decreases after masking. Thus the
  advantage holds for several backbones in this fixed keyword-matched test, but
  the test does not isolate any negative tier or measure program correctness.
  Appendix Table~\ref{tab:app-bm25-results} gives absolute scores and paired between-system differences. An illustrative
  query appears in Appendix Figure~\ref{fig:qualitative}.

\begin{figure}[!htbp]
  \centering
  \includegraphics[width=\linewidth]{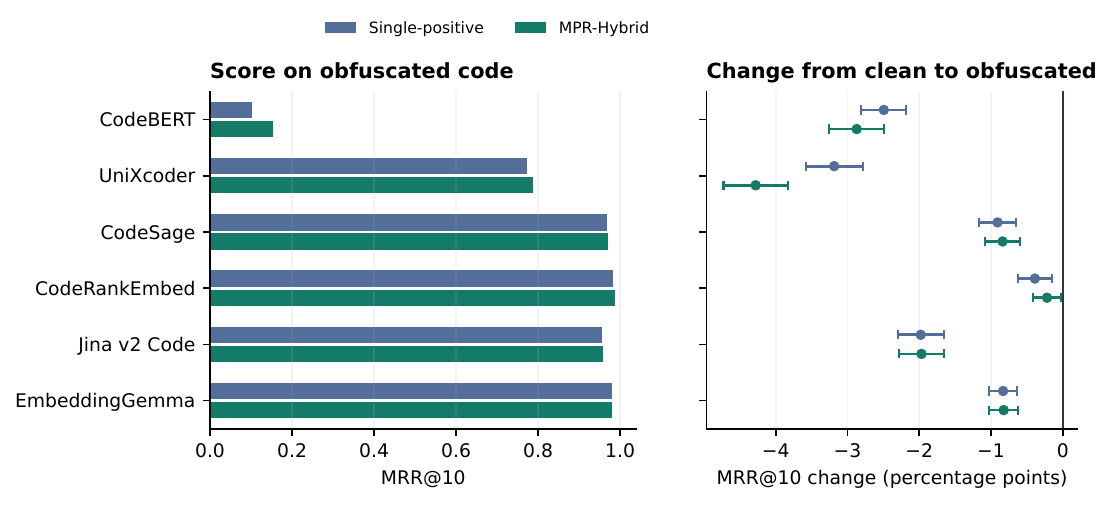}
  \caption{AdvTest Python: MRR@10 on obfuscated code (left) and
  change from clean code (right). More negative changes mean larger drops.
  Whiskers are paired 95\% query intervals.}
  \label{fig:advtest}
  \end{figure}

  For the identifier-obfuscation part of RQ2, we use AdvTest to ask whether retrieval depends on familiar
  names in Python code. It provides matched clean and identifier-obfuscated
  candidates for the same queries (Figure~\ref{fig:advtest}).

  AdvTest keeps candidate identities and known positives aligned
  across the clean and obfuscated versions. We therefore compare both each
  system's score on obfuscated code and its drop from clean code. MPR-Hybrid
  scores higher on obfuscated code for five backbones, while EmbeddingGemma is
  nearly tied. However, its drop from clean to obfuscated
  code is larger than the single-positive baseline's for CodeBERT and UniXcoder.
  A higher obfuscated score therefore does not by itself mean greater resistance
  to identifier changes. Appendix Table~\ref{tab:app-adv-results} gives the absolute
  clean and obfuscated scores with paired between-system intervals.

\FloatBarrier

\subsection{Effect of documentation overlap on Python retrieval}
  \label{sec:transfer-leakage}

  The BM25 and AdvTest checks above leave candidate documentation in
  place. RQ3 asks whether this documentation contributes to the Python transfer gain. We audited the Python evaluation candidates and found that the
  known-positive code includes the query text
  verbatim in its documentation for most or all queries in every Python test
  with a confirmed MPR-Hybrid gain. We test this dependence by removing
  docstrings and comments from CodeSearchNet Python candidates and scoring the
  same locked adapters again. We compared each candidate's parsed code structure
  (its abstract syntax tree, or AST) before and after removal, ignoring
  docstrings, to verify that identifiers and the remaining structure stayed
  unchanged wherever parsing succeeded. The 247
  candidates that cannot be parsed are left unchanged. Queries, relevance
  labels, candidate identities, and row order stay fixed.

  Removing documentation changes four of the six Python comparisons
  (Table~\ref{tab:stripped}). CodeBERT and CodeSage-Small lose their confirmed
  gains, UniXcoder changes from a gain to a loss, and EmbeddingGemma changes
  from inconclusive to a loss. Only CodeRankEmbed and Jina v2 Code retain
  confirmed gains. For the four newer backbones, the frozen encoder scores
  close to both adapters on stripped code. The same pattern holds after
  excluding queries with any remaining verbatim overlap. These results show
  that several Python gains are sensitive to documentation removal. They do
  not establish a general improvement in retrieval without documentation.

  \begin{table}[!htbp]
\papertablestyle
  \caption{CodeSearchNet Python MRR@10. $\Delta$ is MPR-Hybrid minus
  the single-positive baseline (paired 95\% query intervals).}
  \label{tab:stripped}
  \begin{tabular*}{\linewidth}{@{\extracolsep{\fill}}lrrr@{}}
  \toprule
  Backbone & Original $\Delta$ & Stripped $\Delta$ & Frozen base (stripped) \\
  \midrule
CodeBERT & $+0.05\;[+0.05,+0.06]$ & $+0.001\;[-\mathord{<}0.001,+0.001]$ & 0.008 \\
UniXcoder & $+0.02\;[+0.02,+0.03]$ & $-0.05\;[-0.05,-0.04]$ & 0.49 \\
CodeSage-Small & $+0.005\;[+0.003,+0.006]$ & $+0.001\;[-0.001,+0.003]$ & 0.76 \\
CodeRankEmbed & $+0.006\;[+0.005,+0.007]$ & $+0.004\;[+0.003,+0.005]$ & 0.85 \\
Jina v2 Code & $+0.002\;[+0.001,+0.003]$ & $+0.003\;[+0.001,+0.004]$ & 0.80 \\
EmbeddingGemma & $+\mathord{<}0.001\;[-\mathord{<}0.001,+\mathord{<}0.001]$ & $-0.001\;[-0.001,-\mathord{<}0.001]$ & 0.85 \\
  \bottomrule
  \end{tabular*}
  \end{table}

\FloatBarrier

\section{Limitations and future work}

This audit evaluates complete training systems under the tested protocols. Their differences in loss, negative selection, and LoRA placement prevent attributing gains to any one component. Query-based intervals from a single training seed do not measure variation across training runs. Future matched-budget
studies should change one component at a time with the same backbone and negative count, repeat key runs across seeds, and
retrain adapters with matched LoRA targets. For negative mining, they should vary the Tier-2 pool size and
similarity bounds and ensure Tier 3 is sampled before comparing retrieval. Tier 3 was unused here, so we cannot infer whether
cross-language negatives help.

For CodeSage-Small and CodeRankEmbed MPR-Hybrid, validation selected checkpoints during the initial phase in which the learning rate increases (warmup). Appendix Section~\ref{app:warmup-selection} records the selected checkpoints and learning rates. These results describe the selected adapters under the tested training schedule. They do not establish how these backbones would perform after more extensive optimization, or whether warmup caused the near-frozen scores.

CodeContests ranks accepted solutions against code from other problems, not rejected submissions to the same
unseen problem. BM25 tests keyword-similar candidates and AdvTest changes identifiers, but neither measures program
correctness. Future tests should rank accepted and rejected solutions to one unseen problem in larger pools with multiple
judged positives and negatives.

Documentation removal shows that several Python transfer comparisons are sensitive to candidate documentation, without isolating the training mechanism responsible.
CodeSearchNet Java has only 0.40\% verbatim query overlap, but Java candidates exclude Javadoc whereas Python candidates
include docstrings, so this is not a controlled language comparison. Future work should vary documentation overlap while
keeping queries, candidate identities, and relevance labels fixed.

\section{Conclusion}

The central finding is that gains over another adapter do not necessarily establish gains over the frozen encoder, and their interpretation depends on the evaluation protocol. Compared with the single-positive in-batch
baseline, MPR-Hybrid has no confirmed gain among the available CodeContests official-test pairs. In zero-shot CodeSearchNet
Java transfer, it gains on three of six backbones, declines on two, and leaves one comparison inconclusive.
None of those three Java gains over the single-positive baseline is a gain over the frozen encoder. Python transfer
initially looks more favorable, but removing candidate documentation and comments eliminates or reverses several gains while
two remain confirmed over the single-positive baseline. These remaining wins do not by themselves establish improvement over frozen encoders. Together, the transfer comparisons (RQ1), tests on unseen problems and altered candidates (RQ2), and documentation-removal analysis (RQ3) identify conditional benefits and limits of the tested adaptation systems.

More broadly, this study shows why solution-set training should be evaluated against both a single-positive
adapter and the original pretrained encoder, using candidate pools that limit simple text matching. That gives future work
a clearer way to test whether learning from multiple solutions improves code retrieval.

\section*{AI Use Statement}
Codex assisted with finding and synthesizing relevant literature, implementing and checking code, setting up experiments, inspecting results, preparing figures and tables, and drafting and editing parts of this manuscript. Gemini Notebook (formerly NotebookLM) was used to organize the papers and research notes we gathered, compare ideas across those sources, and help formulate possible research approaches. Both tools provided feedback on evaluation design and interpretation. The authors reviewed and revised AI-assisted material, checked reported results against saved run records, made the final decisions about the methods, experiments, and claims, and take responsibility for the paper.

\section*{Reproducibility Statement}
To support reproducibility of the reported comparisons, we document how the adapters were trained, which checkpoints were selected, and which code candidates were ranked in each evaluation. Section~\ref{sec:method} describes the training data, adaptation systems, and evaluation protocols, while Section~\ref{sec:experiments} explains the retrieval metrics and uncertainty estimates. The appendix supplements these descriptions with run settings, evaluation-set sizes, and detailed results, including the documentation-removal analysis. Saved configuration files and evaluation records link the reported scores to the selected checkpoints and candidate pools.

\FloatBarrier   % flush any remaining body figures so none spill into the references
\bibliography{references}

\begin{thebibliography}{24}
\providecommand{\natexlab}[1]{#1}
\providecommand{\url}[1]{\texttt{#1}}
\expandafter\ifx\csname urlstyle\endcsname\relax
  \providecommand{\doi}[1]{doi: #1}\else
  \providecommand{\doi}{doi: \begingroup \urlstyle{rm}\Url}\fi

\bibitem[Chaturvedi et~al.(2025)Chaturvedi, Chadha, and
  Bindschaedler]{chaturvedi2025loracode}
Saumya Chaturvedi, Aman Chadha, and Laurent Bindschaedler.
\newblock {LoRACode}: {LoRA} adapters for code embeddings.
\newblock In \emph{Deep Learning for Code (DL4C) Workshop at ICLR 2025}, 2025.

\bibitem[{CodeSage}(2024)]{codesagecard}
{CodeSage}.
\newblock {CodeSage-Small} model card.
\newblock Hugging Face, 2024.
\newblock URL \url{https://huggingface.co/codesage/codesage-small}.
\newblock Accessed September 2026.

\bibitem[Fan et~al.(2025)Fan, Li, Ge, Huang, and
  Luo]{effective2025hardnegative}
Ye~Fan, Chuanyi Li, Jidong Ge, LiGuo Huang, and Bin Luo.
\newblock Effective hard negative mining for contrastive learning-based code
  search.
\newblock \emph{ACM Transactions on Software Engineering and Methodology},
  34\penalty0 (3):\penalty0 1--35, 2025.

\bibitem[Feng et~al.(2020)Feng, Guo, Tang, Duan, Feng, Gong, Shou, Qin, Liu,
  Jiang, and Zhou]{feng2020codebert}
Zhangyin Feng, Daya Guo, Duyu Tang, Nan Duan, Xiaocheng Feng, Ming Gong, Linjun
  Shou, Bing Qin, Ting Liu, Daxin Jiang, and Ming Zhou.
\newblock {CodeBERT}: A pre-trained model for programming and natural
  languages.
\newblock In \emph{Findings of the Association for Computational Linguistics:
  EMNLP 2020}, pp.\  1536--1547. Association for Computational Linguistics,
  2020.

\bibitem[Gao et~al.(2025)Gao, Zhan, Li, Yu, Zhang, Chen, Zhang, and
  Li]{gao2025oasis}
Zuchen Gao, Zizheng Zhan, Xianming Li, Erxin Yu, Haotian Zhang, Bin Chen, Yuqun
  Zhang, and Jing Li.
\newblock {OASIS}: Order-augmented strategy for improved code search.
\newblock In \emph{Proceedings of the 63rd Annual Meeting of the Association
  for Computational Linguistics (Volume 1: Long Papers)}, pp.\  18451--18467.
  Association for Computational Linguistics, 2025.

\bibitem[Gong et~al.(2024)Gong, Wu, Liang, Wang, Chen, Liu, and
  Zheng]{gong2024cosqaplus}
Jing Gong, Yanghui Wu, Linxi Liang, Yanlin Wang, Jiachi Chen, Mingwei Liu, and
  Zibin Zheng.
\newblock {CoSQA+}: Pioneering the multi-choice code search benchmark with
  test-driven agents.
\newblock \emph{arXiv preprint arXiv:2406.11589}, 2024.

\bibitem[{Google}(2025)]{embeddinggemmacard}
{Google}.
\newblock {EmbeddingGemma 300M} model card.
\newblock Hugging Face, 2025.
\newblock URL \url{https://huggingface.co/google/embeddinggemma-300m}.
\newblock Accessed September 2026.

\bibitem[Guo et~al.(2022)Guo, Lu, Duan, Wang, Zhou, and Yin]{guo2022unixcoder}
Daya Guo, Shuai Lu, Nan Duan, Yanlin Wang, Ming Zhou, and Jian Yin.
\newblock {UniXcoder}: Unified cross-modal pre-training for code
  representation.
\newblock In \emph{Proceedings of the 60th Annual Meeting of the Association
  for Computational Linguistics (Volume 1: Long Papers)}, pp.\  7212--7225.
  Association for Computational Linguistics, 2022.

\bibitem[Hu et~al.(2022)Hu, Shen, Wallis, Allen-Zhu, Li, Wang, Wang, and
  Chen]{hu2022lora}
Edward~J. Hu, Yelong Shen, Phillip Wallis, Zeyuan Allen-Zhu, Yuanzhi Li, Shean
  Wang, Lu~Wang, and Weizhu Chen.
\newblock {LoRA}: Low-rank adaptation of large language models.
\newblock In \emph{International Conference on Learning Representations
  (ICLR)}, 2022.

\bibitem[Huang et~al.(2021)Huang, Tang, Shou, Gong, Xu, Jiang, Zhou, and
  Duan]{huang2021cosqa}
Junjie Huang, Duyu Tang, Linjun Shou, Ming Gong, Ke~Xu, Daxin Jiang, Ming Zhou,
  and Nan Duan.
\newblock {CoSQA}: 20,000+ web queries for code search and question answering.
\newblock In \emph{Proceedings of the 59th Annual Meeting of the Association
  for Computational Linguistics and the 11th International Joint Conference on
  Natural Language Processing (Volume 1: Long Papers)}, pp.\  5690--5700.
  Association for Computational Linguistics, 2021.

\bibitem[Husain et~al.(2019)Husain, Wu, Gazit, Allamanis, and
  Brockschmidt]{husain2019codesearchnet}
Hamel Husain, Ho-Hsiang Wu, Tiferet Gazit, Miltiadis Allamanis, and Marc
  Brockschmidt.
\newblock {CodeSearchNet} challenge: Evaluating the state of semantic code
  search.
\newblock \emph{arXiv preprint arXiv:1909.09436}, 2019.

\bibitem[{Jina AI}(2024)]{jinacodecard}
{Jina AI}.
\newblock {Jina Embeddings v2 Base Code} model card.
\newblock Hugging Face, 2024.
\newblock URL \url{https://huggingface.co/jinaai/jina-embeddings-v2-base-code}.
\newblock Accessed September 2026.

\bibitem[Khosla et~al.(2020)Khosla, Teterwak, Wang, Sarna, Tian, Isola,
  Maschinot, Liu, and Krishnan]{khosla2020supervised}
Prannay Khosla, Piotr Teterwak, Chen Wang, Aaron Sarna, Yonglong Tian, Phillip
  Isola, Aaron Maschinot, Ce~Liu, and Dilip Krishnan.
\newblock Supervised contrastive learning.
\newblock In \emph{Advances in Neural Information Processing Systems},
  volume~33, pp.\  18661--18673, 2020.

\bibitem[Li et~al.(2025)Li, Dong, Lee, Xia, Zhang, Dai, Wang, and
  Tang]{li2025coir}
Xiangyang Li, Kuicai Dong, Yi~Quan Lee, Wei Xia, Hao Zhang, Xinyi Dai, Yasheng
  Wang, and Ruiming Tang.
\newblock {CoIR}: A comprehensive benchmark for code information retrieval
  models.
\newblock \emph{arXiv preprint arXiv:2407.02883}, 2025.
\newblock ACL 2025 (Main Conference).

\bibitem[Li et~al.(2022)Li, Choi, Chung, Kushman, Schrittwieser, Leblond,
  Eccles, Keeling, Gimeno, Dal~Lago, Hubert, Choy, de~Masson~d'Autume,
  Babuschkin, Chen, Huang, Welbl, Gowal, Cherepanov, Molloy, Mankowitz,
  Sutherland~Robson, Kohli, de~Freitas, Kavukcuoglu, and
  Vinyals]{li2022competition}
Yujia Li, David Choi, Junyoung Chung, Nate Kushman, Julian Schrittwieser,
  R{\'e}mi Leblond, Tom Eccles, James Keeling, Felix Gimeno, Agustin Dal~Lago,
  Thomas Hubert, Peter Choy, Cyprien de~Masson~d'Autume, Igor Babuschkin,
  Xinyun Chen, Po-Sen Huang, Johannes Welbl, Sven Gowal, Alexey Cherepanov,
  James Molloy, Daniel~J. Mankowitz, Esme Sutherland~Robson, Pushmeet Kohli,
  Nando de~Freitas, Koray Kavukcuoglu, and Oriol Vinyals.
\newblock Competition-level code generation with {AlphaCode}.
\newblock \emph{Science}, 378\penalty0 (6624):\penalty0 1092--1097, 2022.

\bibitem[Lu et~al.(2021)Lu, Guo, Ren, Huang, Svyatkovskiy, Blanco, Clement,
  Drain, Jiang, Tang, Li, Zhou, Shou, Zhou, Tufano, Gong, Zhou, Duan,
  Sundaresan, Deng, Fu, and Liu]{lu2021codexglue}
Shuai Lu, Daya Guo, Shuo Ren, Junjie Huang, Alexey Svyatkovskiy, Ambrosio
  Blanco, Colin Clement, Dawn Drain, Daxin Jiang, Duyu Tang, Ge~Li, Lidong
  Zhou, Linjun Shou, Long Zhou, Michele Tufano, Ming Gong, Ming Zhou, Nan Duan,
  Neel Sundaresan, Shao~Kun Deng, Shengyu Fu, and Shujie Liu.
\newblock {CodeXGLUE}: A machine learning benchmark dataset for code
  understanding and generation.
\newblock \emph{arXiv preprint arXiv:2102.04664}, 2021.
\newblock NeurIPS 2021 Datasets and Benchmarks Track; includes the AdvTest
  code-search task.

\bibitem[Nussbaum et~al.(2025)Nussbaum, Morris, Duderstadt, and
  Mulyar]{nussbaum2025nomicembed}
Zach Nussbaum, John~X. Morris, Brandon Duderstadt, and Andriy Mulyar.
\newblock Nomic embed: Training a reproducible long context text embedder.
\newblock \emph{arXiv preprint arXiv:2402.01613}, 2025.

\bibitem[Robertson \& Zaragoza(2009)Robertson and Zaragoza]{robertson2009bm25}
Stephen Robertson and Hugo Zaragoza.
\newblock The probabilistic relevance framework: {BM25} and beyond.
\newblock \emph{Foundations and Trends in Information Retrieval}, 3\penalty0
  (4):\penalty0 333--389, 2009.

\bibitem[Schulman(2025)]{schulman2025lorawithoutregret}
John Schulman.
\newblock {LoRA Without Regret}.
\newblock Thinking Machines Lab blog, September 2025.
\newblock URL \url{https://thinkingmachines.ai/blog/lora/}.

\bibitem[Suresh et~al.(2025)Suresh, Gangi~Reddy, Xu, Nussbaum, Mulyar,
  Duderstadt, and Ji]{suresh2025cornstack}
Tarun Suresh, Revanth Gangi~Reddy, Yifei Xu, Zach Nussbaum, Andriy Mulyar,
  Brandon Duderstadt, and Heng Ji.
\newblock {CoRNStack}: High-quality contrastive data for better code retrieval
  and reranking.
\newblock In \emph{International Conference on Learning Representations
  (ICLR)}, 2025.

\bibitem[van~den Oord et~al.(2018)van~den Oord, Li, and
  Vinyals]{oord2018representation}
Aaron van~den Oord, Yazhe Li, and Oriol Vinyals.
\newblock Representation learning with contrastive predictive coding.
\newblock \emph{arXiv preprint arXiv:1807.03748}, 2018.

\bibitem[Wang et~al.(2026)Wang, Huang, Fang, and Wang]{wang2026clarc}
Kaicheng Wang, Liyan Huang, Weike Fang, and Weihang Wang.
\newblock {CLARC}: {C}/{C++} benchmark for robust code search.
\newblock In \emph{International Conference on Learning Representations
  (ICLR)}, 2026.

\bibitem[Xue et~al.(2026)Xue, Liao, Qin, Zhang, Mu, Zhou, and Yu]{xue2026coreb}
Siqiao Xue, Zihan Liao, Jin Qin, Ziyin Zhang, Yixiang Mu, Fan Zhou, and Hang
  Yu.
\newblock Beyond retrieval: A multitask benchmark and model for code search.
\newblock \emph{arXiv preprint arXiv:2605.04615}, 2026.

\bibitem[Zhu et~al.(2022)Zhu, Jain, Suresh, Ravindran, Tipirneni, and
  Reddy]{zhu2022xlcost}
Ming Zhu, Aneesh Jain, Karthik Suresh, Roshan Ravindran, Sindhu Tipirneni, and
  Chandan~K. Reddy.
\newblock {XLCoST}: A benchmark dataset for cross-lingual code intelligence.
\newblock \emph{arXiv preprint arXiv:2206.08474}, 2022.

\end{thebibliography}
\bibliographystyle{iclr2027_conference}

\clearpage
\appendix
\setcounter{table}{0}
\setcounter{figure}{0}
\renewcommand{\thetable}{S\arabic{table}}
\renewcommand{\thefigure}{S\arabic{figure}}
\renewcommand{\theHtable}{appendix.\arabic{table}}
\renewcommand{\theHfigure}{appendix.\arabic{figure}}
\section{Data preparation and training settings}
\label{app:configuration}

\subsection{Metadata pool construction}
\label{app:metadata}

Preprocessing handles training and validation separately. It assigns identifiers to supported-language submissions and stores each solution's problem and language. Accepted solution IDs are grouped by problem and language. Rejected solution IDs form same-problem pools, and separate lists identify rejected submissions in other supported languages. These mappings let the sampler retrieve candidates by identity without rejoining the full corpus.

Each problem--language pair with an accepted solution receives a query entry containing the problem description. The saved query-key list fixes the order of these entries, and query embeddings follow that same order. Similarity search uses these embeddings to find eligible candidates from other problems. The cache stores candidate problem IDs, from which the sampler later draws rejected solution IDs. Appendix Section~\ref{app:tier-use} gives the similarity bounds, pool limits, and sampling order.

The saved artifacts contain the identifier mappings, solution pools, query text, ordered query keys, and query-embedding array. The current CodeBERT metadata pipeline also records the source-data checksum, encoder profile, pooling and token-length settings, and candidate-search configuration in a manifest. It checks that generated embeddings are finite and match the number of query keys, and rejects a completed cache whose recorded configuration differs from the requested one unless rebuilding is explicitly requested. These checks document the current pipeline without assuming that older runs recorded the same metadata.

Offline construction removes repeated corpus joins and problem-candidate searches from the training loop. Candidate encoding and memory-bank refresh still occur during training. We did not measure an online-versus-offline timing comparison, so this design does not establish a wall-clock speedup. The single-positive baseline uses the problem and accepted-solution identities but obtains its negatives from the other paired codes in each batch.

\subsection{Candidate pools and observed tier use}
\label{app:tier-use}

Each MPR-Hybrid group uses one problem query, five accepted solutions, and ten selected rejected solutions. Tier 1 contains rejected solutions from the same problem in the target language. Tier 2 contains rejected solutions from different problems in the target language. Offline metadata retains up to 50 problem candidates with query similarity in $[0.30,0.90)$, and the runtime samples up to ten of those problems and up to five rejected solutions per sampled problem. Tier 3 contains rejected solutions from the same problem in another supported language. The sampler fills the ten negative slots in Tier 1, then Tier 2, then Tier 3. Similarity defines candidate eligibility and does not establish algorithmic equivalence.

Table~\ref{tab:app-tier-use} reports min--max ranges of the observed tier shares across runs with available logs. Tier 3 candidates were available but not selected in these runs, so this study does not measure the contribution of cross-language negatives.

\begin{table}[!htbp]
\papertablestyle
\caption{Observed MPR-Hybrid negative-selection shares for CodeBERT, UniXcoder, CodeSage-Small, Jina v2 Code, and EmbeddingGemma.}
\label{tab:app-tier-use}
\begin{tabular*}{\linewidth}{@{\extracolsep{\fill}}lrrr@{}}
\toprule
Target language & Tier 1 & Tier 2 & Tier 3 \\
\midrule
C++ & 97.1--97.3\% & 2.7--2.9\% & 0.0\% \\
Java & 90.1--90.3\% & 9.7--9.9\% & 0.0\% \\
Python & 85.3--85.7\% & 14.3--14.7\% & 0.0\% \\
\bottomrule
\end{tabular*}
\end{table}

\subsection{Training configuration and evaluation-set sizes}
\label{app:training}

\textbf{Evaluation-set sizes.} The official CodeContests tests contain 165 C++, 140 Java, and 122 Python queries. CodeSearchNet contains 26,909 Java and 22,176 Python queries. The BM25 study contains 21,947 Python queries with 101 candidates each. AdvTest uses 9,931 examples shared by its clean and identifier-obfuscated sources, rather than the full 19,210-example split, so its absolute scores are not directly comparable with published full-split results.

The systems use validation-selected adapters and the same candidate pool within each evaluation. The single-positive in-batch baseline pairs each query with one accepted solution in a logical batch of 128. Its other 127 code examples act as negatives, and it uses the InfoNCE loss with temperature 0.2. MPR-Hybrid instead trains with five accepted solutions and ten selected rejected submissions per query, using the MPPC loss with temperature 0.05. The baseline applies LoRA to attention query and value projections, while MPR-Hybrid targets MLP projections except for the CodeBERT C++ adapter, which targets attention query and value projections. We compare these complete training systems, not the two losses in isolation.

Tables~\ref{tab:app-asymmetry} and~\ref{tab:app-trainable-params} separate batch settings from trainable parameter counts. The single-positive batch contains 128 query--code pairs, whose other codes serve as negatives even when the pairs are encoded in smaller chunks. For MPR-Hybrid, $B_{\mathrm{phys}}$ is the number of groups processed together, accumulation is the number of batches before an optimizer update, and $B_{\mathrm{eff}}$ is their product. CodeRankEmbed MPR-Hybrid used a physical batch of 4 with eight accumulation steps, giving an effective batch of 32 because it was trained on a different GPU setup. The CodeSage-Small, Jina v2 Code, and EmbeddingGemma runs summarized in these tables used a single 40~GB A100 GPU on Google Colab. Fresh runs were capped at 500 optimizer updates with LoRA rank 64 and alpha 128, and validation selected the reported checkpoints.

\paragraph{Checkpoint selection during warmup.}
\label{app:warmup-selection}
The learning-rate schedule uses 500 optimizer updates of warmup toward $2\times10^{-5}$. This spans the full 500-update budget of the fresh runs. CodeSage-Small MPR-Hybrid selected update 25 in C++, Java, and Python, with a logged learning rate of $10^{-6}$. CodeRankEmbed MPR-Hybrid selected checkpoints after 50 training batches for C++ and Java and 150 batches for Python, at learning rates of $2.4\times10^{-7}$ and $7.2\times10^{-7}$, respectively. These runs accumulated gradients over eight batches before each optimizer update. All six selected checkpoints lie within warmup.

\begin{table}[!htbp]
\papertablestyle
\caption{Encoder layers and batch sizes by backbone.}
\label{tab:app-asymmetry}
\begin{tabular*}{\linewidth}{@{\extracolsep{\fill}}lrrrrr@{}}
\toprule
Backbone & \shortstack{Encoder\\layers} & \shortstack{Single-positive\\batch} & \shortstack{MPR-Hybrid\\$B_{\mathrm{phys}}$} & \shortstack{MPR-Hybrid\\accumulation} & \shortstack{MPR-Hybrid\\$B_{\mathrm{eff}}$} \\
\midrule
CodeBERT (C++) & 12 & 128 & 128 & 1 & 128 \\
CodeBERT (Java/Python) & 12 & 128 & 48 & 1 & 48 \\
UniXcoder & 12 & 128 & 48 & 1 & 48 \\
CodeSage-Small & 6 & 128 & 24 & 1 & 24 \\
CodeRankEmbed & 12 & 128 & 4 & 8 & 32 \\
Jina v2 Code & 12 & 128 & 24 & 1 & 24 \\
EmbeddingGemma & 24 & 128 & 48 & 1 & 48 \\
\bottomrule
\end{tabular*}
\end{table}

\begin{table}[!htbp]
\papertablestyle
\caption{Trainable adapter parameters by backbone, in millions (M). Values are rounded to two decimal places.}
\label{tab:app-trainable-params}
\begin{tabular*}{\linewidth}{@{\extracolsep{\fill}}lrr@{}}
\toprule
Backbone & \shortstack{Single-positive\\parameters (M)} & \shortstack{MPR-Hybrid\\parameters (M)} \\
\midrule
CodeBERT (C++) & 2.36 & 2.36 \\
CodeBERT (Java/Python) & 2.36 & 1.97 \\
UniXcoder & 2.36 & 1.97 \\
CodeSage-Small & 1.57 & 1.31 \\
CodeRankEmbed & 2.36 & 8.85 \\
Jina v2 Code & 2.36 & 2.75 \\
EmbeddingGemma & 3.93 & 1.47 \\
\bottomrule
\end{tabular*}
\end{table}

Table~\ref{tab:app-hyperparam} gives the settings shared by the fresh adapter runs.

\begin{table}[!htbp]
\papertablestyle
\caption{Shared settings for the fresh adapter runs.}
\label{tab:app-hyperparam}
\begin{tabular*}{\linewidth}{@{\extracolsep{\fill}}ll@{}}
\toprule
Setting & Value \\
\midrule
LoRA rank & 64 \\
LoRA alpha & 128 \\
LoRA dropout & 0.1 \\
Maximum optimizer updates & 500 \\
Validation metric & sampled nDCG@10 \\
Early stopping patience & 3 \\
Early stopping min delta & 0.005 \\
Early stopping min steps & 150 \\
Validation frequency & every 25 steps \\
Max code / query length & 512 / 512 tokens \\
Pooling & per-backbone recorded profile (CLS, mean, or native projection) \\
Training seed & 42 (single seed) \\
\bottomrule
\end{tabular*}
\end{table}

\section{CodeContests test results}
\label{app:absolute}
\label{app:paired-intervals}

The tables below follow the evaluation sequence in Section~\ref{sec:experiments}. Each combined table separates absolute MRR@10 and nDCG@10 scores into panels (a) and (b), followed by paired differences in panel (c). The saved results also include MRR@1, MRR@5, Recall@1, Recall@5, and Recall@10. Scores, differences, and interval bounds use two decimal places, or three for nonzero magnitudes below 0.01. A signed \ensuremath{\mathord{<}}0.001 marks a nonzero magnitude too small to display at three decimal places. Main-text differences use full-precision records, so subtracting rounded table values may differ in the last digit. Frozen encoders use the same locked candidate pools as their adapted counterparts.

Each paired-difference panel gives the MPR-Hybrid minus single-positive baseline difference and its 95\% query-bootstrap interval. Both adapters rank the same fixed candidates within a test. The saved results use 10,000 resamples with seed 42. The two-metric win/loss rule uses unrounded interval bounds, so a rounded endpoint should not be used to decide whether an interval includes zero. These intervals measure variation across evaluation queries for the selected adapters, not variation across training runs.

\begingroup
\papertablestyle
\begin{longtable}{@{}p{\linewidth}@{}}
\caption{CodeContests official-test results. Panels (a) and (b) report absolute scores. Panel (c) reports MPR-Hybrid minus the single-positive baseline with paired 95\% query intervals.}\label{tab:app-cc-results} \\
\endfirsthead
\caption[]{CodeContests official-test results (continued).} \\
\endhead
\endfoot
\endlastfoot

{\raggedright\textbf{(a) Absolute MRR@10}\par}\smallskip
\begin{tabular*}{\linewidth}{@{\extracolsep{\fill}}llrrr@{}}
\toprule
Backbone & Language & Frozen & Single-positive & MPR-Hybrid \\
\midrule
CodeBERT & C++ & 0.82 & 0.82 & 0.85 \\
 & Java & 0.82 & 0.82 & 0.84 \\
 & Python & 0.87 & 0.88 & 0.90 \\
\addlinespace[2pt]
UniXcoder & C++ & 0.91 & 0.97 & 0.95 \\
 & Java & 0.81 & 0.95 & 0.88 \\
 & Python & 0.88 & 0.93 & 0.92 \\
\addlinespace[2pt]
CodeSage-Small & C++ & 0.95 & 0.99 & 0.95 \\
 & Java & 0.92 & 0.94 & 0.92 \\
 & Python & 0.95 & 0.96 & 0.95 \\
\addlinespace[2pt]
CodeRankEmbed & C++ & 0.96 & 0.98 & 0.96 \\
 & Java & 0.94 & 0.95 & 0.94 \\
 & Python & 0.96 & 0.96 & 0.96 \\
\addlinespace[2pt]
Jina v2 Code & C++ & 0.96 & 0.96 & 0.97 \\
 & Java & 0.91 & 0.95 & 0.93 \\
 & Python & 0.96 & 0.96 & 0.95 \\
\addlinespace[2pt]
EmbeddingGemma & C++ & 1.00 & 1.00 & 1.00 \\
 & Java & 0.99 & 0.99 & 0.99 \\
 & Python & 1.00 & 0.99 & 1.00 \\
\bottomrule
\end{tabular*} \\[6pt]

\vspace{6pt}
{\raggedright\textbf{(b) Absolute nDCG@10}\par}\smallskip
\begin{tabular*}{\linewidth}{@{\extracolsep{\fill}}llrrr@{}}
\toprule
Backbone & Language & Frozen & Single-positive & MPR-Hybrid \\
\midrule
CodeBERT & C++ & 0.80 & 0.79 & 0.83 \\
 & Java & 0.80 & 0.79 & 0.81 \\
 & Python & 0.84 & 0.83 & 0.85 \\
\addlinespace[2pt]
UniXcoder & C++ & 0.85 & 0.96 & 0.90 \\
 & Java & 0.78 & 0.94 & 0.85 \\
 & Python & 0.84 & 0.93 & 0.88 \\
\addlinespace[2pt]
CodeSage-Small & C++ & 0.95 & 0.98 & 0.95 \\
 & Java & 0.90 & 0.94 & 0.90 \\
 & Python & 0.93 & 0.95 & 0.93 \\
\addlinespace[2pt]
CodeRankEmbed & C++ & 0.95 & 0.98 & 0.95 \\
 & Java & 0.92 & 0.95 & 0.92 \\
 & Python & 0.94 & 0.95 & 0.94 \\
\addlinespace[2pt]
Jina v2 Code & C++ & 0.95 & 0.95 & 0.96 \\
 & Java & 0.90 & 0.95 & 0.92 \\
 & Python & 0.93 & 0.94 & 0.94 \\
\addlinespace[2pt]
EmbeddingGemma & C++ & 1.00 & 1.00 & 1.00 \\
 & Java & 0.99 & 0.99 & 0.99 \\
 & Python & 0.99 & 0.99 & 1.00 \\
\bottomrule
\end{tabular*} \\[6pt]
\phantomsection\label{tab:app-cc-intervals}

\vspace{6pt}
{\raggedright\textbf{(c) Paired differences}\par}\smallskip
\begin{tabular*}{\linewidth}{@{\extracolsep{\fill}}llcc@{}}
\toprule
Backbone & Language & $\Delta$ MRR@10 [95\% CI] & $\Delta$ nDCG@10 [95\% CI] \\
\midrule
CodeBERT & C++ & $+0.03\;[-0.03,+0.09]$ & $+0.04\;[+0.001,+0.07]$ \\
 & Java & $+0.02\;[-0.01,+0.06]$ & $+0.02\;[-0.009,+0.05]$ \\
 & Python & $+0.01\;[-0.02,+0.05]$ & $+0.01\;[-0.007,+0.03]$ \\
\addlinespace[2pt]
UniXcoder & C++ & $-0.02\;[-0.05,+0.002]$ & $-0.06\;[-0.08,-0.04]$ \\
 & Java & $-0.07\;[-0.11,-0.03]$ & $-0.09\;[-0.11,-0.06]$ \\
 & Python & $-0.02\;[-0.06,+0.02]$ & $-0.05\;[-0.08,-0.02]$ \\
\addlinespace[2pt]
CodeSage-Small & C++ & $-0.04\;[-0.07,-0.02]$ & $-0.03\;[-0.05,-0.02]$ \\
 & Java & $-0.02\;[-0.06,+0.01]$ & $-0.04\;[-0.07,-0.02]$ \\
 & Python & $-0.006\;[-0.03,+0.02]$ & $-0.01\;[-0.03,+0.004]$ \\
\addlinespace[2pt]
CodeRankEmbed & C++ & $-0.03\;[-0.05,-0.006]$ & $-0.03\;[-0.05,-0.01]$ \\
 & Java & $-0.01\;[-0.04,+0.02]$ & $-0.03\;[-0.05,-0.006]$ \\
 & Python & $-0.002\;[-0.02,+0.02]$ & $-0.01\;[-0.03,+0.001]$ \\
\addlinespace[2pt]
Jina v2 Code & C++ & $+0.006\;[+0.00,+0.02]$ & $+0.001\;[-0.002,+0.005]$ \\
 & Java & $-0.03\;[-0.06,+0.003]$ & $-0.02\;[-0.05,-0.002]$ \\
 & Python & $-0.003\;[-0.03,+0.02]$ & $-0.005\;[-0.02,+0.008]$ \\
\addlinespace[2pt]
EmbeddingGemma & C++ & $+0.00\;[+0.00,+0.00]$ & $-\ensuremath{\mathord{<}}0.001\;[-\ensuremath{\mathord{<}}0.001,+0.00]$ \\
 & Java & $-0.004\;[-0.01,+0.00]$ & $-0.003\;[-0.009,+0.001]$ \\
 & Python & $+0.005\;[+0.00,+0.02]$ & $+0.005\;[+\ensuremath{\mathord{<}}0.001,+0.01]$ \\
\bottomrule
\end{tabular*} \\[6pt]
\end{longtable}
\endgroup

\section{CodeSearchNet transfer results}
\label{app:csn-results}

The combined table gives Java and Python scores for the adapters trained on CodeContests and evaluated on CodeSearchNet without further training.

Table~\ref{tab:app-csn-results}, panels (a) and (b), shows that high absolute Java scores do not imply an improvement from adaptation. For example, UniXcoder MPR-Hybrid scores 0.49 MRR@10 and 0.53 nDCG@10, below its frozen scores of 0.50 and 0.55. CodeBERT's Java scores remain close to zero for all three versions. The Python rows show a different pattern: CodeBERT MPR-Hybrid rises from the frozen 0.16/0.17 to 0.18/0.19, while the four newer backbones remain within 0.001 of frozen on both metrics. The two-metric intervals in panel (c) confirm five Python gains over the single-positive baseline but only three Java gains. Comparisons with frozen encoders are reported separately in Appendix Section~\ref{app:csn-frozen-intervals}.

\begin{table}[H]
\papertablestyle
\caption{CodeSearchNet transfer results without further training. Panels (a) and (b) report absolute scores on the original candidate code. Panel (c) reports MPR-Hybrid minus the single-positive baseline with paired 95\% query intervals.}
\label{tab:app-csn-results}

{\raggedright\textbf{(a) Absolute MRR@10}\par}\smallskip
\begin{tabular*}{\linewidth}{@{\extracolsep{\fill}}llrrr@{}}
\toprule
Backbone & Language & Frozen & Single-positive & MPR-Hybrid \\
\midrule
CodeBERT & Java & 0.004 & 0.003 & 0.001 \\
 & Python & 0.16 & 0.12 & 0.18 \\
\addlinespace[2pt]
UniXcoder & Java & 0.50 & 0.49 & 0.49 \\
 & Python & 0.77 & 0.76 & 0.79 \\
\addlinespace[2pt]
CodeSage-Small & Java & 0.68 & 0.68 & 0.68 \\
 & Python & 0.95 & 0.94 & 0.95 \\
\addlinespace[2pt]
CodeRankEmbed & Java & 0.76 & 0.73 & 0.76 \\
 & Python & 0.96 & 0.95 & 0.96 \\
\addlinespace[2pt]
Jina v2 Code & Java & 0.75 & 0.73 & 0.75 \\
 & Python & 0.94 & 0.94 & 0.94 \\
\addlinespace[2pt]
EmbeddingGemma & Java & 0.78 & 0.78 & 0.78 \\
 & Python & 0.96 & 0.96 & 0.96 \\
\bottomrule
\end{tabular*}\par

\vspace{6pt}
{\raggedright\textbf{(b) Absolute nDCG@10}\par}\smallskip
\begin{tabular*}{\linewidth}{@{\extracolsep{\fill}}llrrr@{}}
\toprule
Backbone & Language & Frozen & Single-positive & MPR-Hybrid \\
\midrule
CodeBERT & Java & 0.004 & 0.004 & 0.001 \\
 & Python & 0.17 & 0.13 & 0.19 \\
\addlinespace[2pt]
UniXcoder & Java & 0.55 & 0.53 & 0.53 \\
 & Python & 0.80 & 0.79 & 0.81 \\
\addlinespace[2pt]
CodeSage-Small & Java & 0.72 & 0.72 & 0.72 \\
 & Python & 0.96 & 0.95 & 0.96 \\
\addlinespace[2pt]
CodeRankEmbed & Java & 0.79 & 0.76 & 0.79 \\
 & Python & 0.97 & 0.96 & 0.97 \\
\addlinespace[2pt]
Jina v2 Code & Java & 0.78 & 0.76 & 0.77 \\
 & Python & 0.95 & 0.95 & 0.95 \\
\addlinespace[2pt]
EmbeddingGemma & Java & 0.80 & 0.80 & 0.80 \\
 & Python & 0.97 & 0.97 & 0.97 \\
\bottomrule
\end{tabular*}\par

\vspace{6pt}
{\raggedright\textbf{(c) Paired differences}\par}\smallskip
\begin{tabular*}{\linewidth}{@{\extracolsep{\fill}}llcc@{}}
\toprule
Backbone & Language & $\Delta$ MRR@10 [95\% CI] & $\Delta$ nDCG@10 [95\% CI] \\
\midrule
CodeBERT & Java & $-0.002\;[-0.003,-0.001]$ & $-0.003\;[-0.003,-0.002]$ \\
 & Python & $+0.05\;[+0.05,+0.06]$ & $+0.06\;[+0.06,+0.06]$ \\
\addlinespace[2pt]
UniXcoder & Java & $+\ensuremath{\mathord{<}}0.001\;[-0.003,+0.004]$ & $+0.003\;[-\ensuremath{\mathord{<}}0.001,+0.007]$ \\
 & Python & $+0.02\;[+0.02,+0.03]$ & $+0.02\;[+0.02,+0.03]$ \\
\addlinespace[2pt]
CodeSage-Small & Java & $+0.002\;[+\ensuremath{\mathord{<}}0.001,+0.004]$ & $+0.002\;[+0.001,+0.004]$ \\
 & Python & $+0.005\;[+0.003,+0.006]$ & $+0.004\;[+0.003,+0.005]$ \\
\addlinespace[2pt]
CodeRankEmbed & Java & $+0.03\;[+0.03,+0.03]$ & $+0.03\;[+0.02,+0.03]$ \\
 & Python & $+0.006\;[+0.005,+0.007]$ & $+0.005\;[+0.004,+0.006]$ \\
\addlinespace[2pt]
Jina v2 Code & Java & $+0.01\;[+0.01,+0.01]$ & $+0.01\;[+0.010,+0.01]$ \\
 & Python & $+0.002\;[+0.001,+0.003]$ & $+0.002\;[+0.001,+0.003]$ \\
\addlinespace[2pt]
EmbeddingGemma & Java & $-0.002\;[-0.003,-0.001]$ & $-0.002\;[-0.002,-0.001]$ \\
 & Python & $+\ensuremath{\mathord{<}}0.001\;[-\ensuremath{\mathord{<}}0.001,+\ensuremath{\mathord{<}}0.001]$ & $+\ensuremath{\mathord{<}}0.001\;[-\ensuremath{\mathord{<}}0.001,+\ensuremath{\mathord{<}}0.001]$ \\
\bottomrule
\end{tabular*}\par

\end{table}

\section{BM25 hard-candidate retrieval}
\label{app:bm25-results}

The clean and identifier-masked results use the same fixed Python candidate identities.

Table~\ref{tab:app-bm25-results}, panels (a) and (b), shows that both adapters exceed 0.95 MRR@10 on clean BM25 pools for CodeSage-Small, CodeRankEmbed, Jina v2 Code, and EmbeddingGemma. Their small between-system differences therefore occur at high absolute scores. By comparison, CodeBERT MPR-Hybrid rises from 0.25 to 0.32 MRR@10 over the single-positive baseline but still has much lower absolute scores. After masking identifiers, Jina v2 Code retains a higher MRR@10 with MPR-Hybrid, although both scores round to 0.95. Panel (c) confirms the corresponding positive differences on both metrics. EmbeddingGemma remains inconclusive in both conditions despite its high absolute scores.

\begin{table}[H]
\papertablestyle
\caption{Fixed Python BM25 pools before and after identifier masking. Panels (a) and (b) report absolute scores. Panel (c) reports MPR-Hybrid minus the single-positive baseline with paired 95\% query intervals.}
\label{tab:app-bm25-results}

{\raggedright\textbf{(a) Absolute MRR@10}\par}\smallskip
\begin{tabular*}{\linewidth}{@{\extracolsep{\fill}}llrr@{}}
\toprule
Backbone & Condition & Single-positive & MPR-Hybrid \\
\midrule
CodeBERT & Clean & 0.25 & 0.32 \\
 & Masked & 0.20 & 0.27 \\
\addlinespace[2pt]
UniXcoder & Clean & 0.82 & 0.84 \\
 & Masked & 0.80 & 0.79 \\
\addlinespace[2pt]
CodeSage-Small & Clean & 0.96 & 0.96 \\
 & Masked & 0.96 & 0.96 \\
\addlinespace[2pt]
CodeRankEmbed & Clean & 0.97 & 0.97 \\
 & Masked & 0.96 & 0.97 \\
\addlinespace[2pt]
Jina v2 Code & Clean & 0.96 & 0.96 \\
 & Masked & 0.95 & 0.95 \\
\addlinespace[2pt]
EmbeddingGemma & Clean & 0.97 & 0.97 \\
 & Masked & 0.97 & 0.97 \\
\bottomrule
\end{tabular*}\par

\vspace{6pt}
{\raggedright\textbf{(b) Absolute nDCG@10}\par}\smallskip
\begin{tabular*}{\linewidth}{@{\extracolsep{\fill}}llrr@{}}
\toprule
Backbone & Condition & Single-positive & MPR-Hybrid \\
\midrule
CodeBERT & Clean & 0.29 & 0.36 \\
 & Masked & 0.24 & 0.32 \\
\addlinespace[2pt]
UniXcoder & Clean & 0.85 & 0.86 \\
 & Masked & 0.83 & 0.82 \\
\addlinespace[2pt]
CodeSage-Small & Clean & 0.97 & 0.97 \\
 & Masked & 0.97 & 0.97 \\
\addlinespace[2pt]
CodeRankEmbed & Clean & 0.97 & 0.98 \\
 & Masked & 0.97 & 0.98 \\
\addlinespace[2pt]
Jina v2 Code & Clean & 0.97 & 0.97 \\
 & Masked & 0.96 & 0.96 \\
\addlinespace[2pt]
EmbeddingGemma & Clean & 0.98 & 0.98 \\
 & Masked & 0.98 & 0.98 \\
\bottomrule
\end{tabular*}\par

\vspace{6pt}
{\raggedright\textbf{(c) Paired differences}\par}\smallskip
\begin{tabular*}{\linewidth}{@{\extracolsep{\fill}}llcc@{}}
\toprule
Backbone & Condition & $\Delta$ MRR@10 [95\% CI] & $\Delta$ nDCG@10 [95\% CI] \\
\midrule
CodeBERT & Clean & $+0.07\;[+0.07,+0.08]$ & $+0.08\;[+0.07,+0.08]$ \\
 & Masked & $+0.07\;[+0.07,+0.07]$ & $+0.07\;[+0.07,+0.08]$ \\
\addlinespace[2pt]
UniXcoder & Clean & $+0.02\;[+0.02,+0.02]$ & $+0.02\;[+0.02,+0.02]$ \\
 & Masked & $-0.02\;[-0.02,-0.01]$ & $-0.01\;[-0.02,-0.01]$ \\
\addlinespace[2pt]
CodeSage-Small & Clean & $+0.004\;[+0.003,+0.005]$ & $+0.003\;[+0.002,+0.004]$ \\
 & Masked & $+0.003\;[+0.002,+0.004]$ & $+0.003\;[+0.002,+0.004]$ \\
\addlinespace[2pt]
CodeRankEmbed & Clean & $+0.004\;[+0.003,+0.005]$ & $+0.003\;[+0.003,+0.004]$ \\
 & Masked & $+0.01\;[+0.010,+0.01]$ & $+0.008\;[+0.008,+0.009]$ \\
\addlinespace[2pt]
Jina v2 Code & Clean & $+0.002\;[+0.001,+0.003]$ & $+0.002\;[+0.001,+0.002]$ \\
 & Masked & $+0.004\;[+0.002,+0.005]$ & $+0.003\;[+0.002,+0.004]$ \\
\addlinespace[2pt]
EmbeddingGemma & Clean & $+\ensuremath{\mathord{<}}0.001\;[-\ensuremath{\mathord{<}}0.001,+\ensuremath{\mathord{<}}0.001]$ & $+\ensuremath{\mathord{<}}0.001\;[-\ensuremath{\mathord{<}}0.001,+\ensuremath{\mathord{<}}0.001]$ \\
 & Masked & $+\ensuremath{\mathord{<}}0.001\;[-\ensuremath{\mathord{<}}0.001,+\ensuremath{\mathord{<}}0.001]$ & $+\ensuremath{\mathord{<}}0.001\;[-\ensuremath{\mathord{<}}0.001,+\ensuremath{\mathord{<}}0.001]$ \\
\bottomrule
\end{tabular*}\par

\end{table}

\subsection{Illustrative retrieval case}

Figure~\ref{fig:qualitative} shows one CodeBERT Python query from the BM25 test. The figure displays the
benchmark's known positive and one keyword-similar distractor from the same 101-code pool. The known positive moves from
rank 12 under the single-positive baseline to rank 1 under MPR-Hybrid. Its docstring repeats the query verbatim, so this
example should be read alongside the documentation-overlap analysis in Section~\ref{sec:transfer-leakage}. It shows one
rank change, not how often such changes occur.

\begin{figure}[H]
\centering
\begin{minipage}{\linewidth}
\footnotesize\textbf{Query:} \texttt{event\_specification : identifier event\_meaning event\_data}
\par\smallskip\textbf{Known positive code}\par
\footnotesize\begin{verbatim}
def p_event_specification(self, p):
    '''event_specification : identifier event_meaning event_data'''
    p[0] = EventSpecNode(identifier=p[1],
                         meaning=p[2],
                         event_data=p[3])
\end{verbatim}
\footnotesize\textbf{BM25 lexical distractor}\par
\footnotesize\begin{verbatim}
def p_polymorphic_event_spec(self, p):
    '''event_specification : identifier TIMES event_meaning event_data'''
    p[0] = EventSpecNode(identifier=p[1],
                         meaning=p[3],
                         event_data=p[4])
\end{verbatim}
\par\smallskip\centering\footnotesize\textbf{Known-positive rank} single-positive baseline 12 $\rightarrow$ MPR-Hybrid 1\par
\footnotesize Same fixed 101-code pool. The displayed distractor has BM25 rank 2.
\end{minipage}
\caption{Illustrative CodeBERT Python retrieval case. The displayed distractor has BM25 rank 2, but is not
necessarily the candidate displaced by MPR-Hybrid. This query was selected after the aggregate analysis.}
\label{fig:qualitative}
\end{figure}

\section{AdvTest identifier-obfuscation results}
\label{app:adv-results}

The clean and obfuscated results use aligned Python queries and candidate pools.

All four newer backbones retain MRR@10 above 0.95 under identifier obfuscation with either adapter. Table~\ref{tab:app-adv-results}, panel (c), reports between-system differences, while Figure~\ref{fig:advtest} in the main text shows how much each system changes from clean code.

\begin{table}[H]
\papertablestyle
\caption{Python AdvTest with clean and identifier-obfuscated code. Panels (a) and (b) report absolute scores. Panel (c) reports MPR-Hybrid minus the single-positive baseline with paired 95\% query intervals.}
\label{tab:app-adv-results}

{\raggedright\textbf{(a) Absolute MRR@10}\par}\smallskip
\begin{tabular*}{\linewidth}{@{\extracolsep{\fill}}llrr@{}}
\toprule
Backbone & Condition & Single-positive & MPR-Hybrid \\
\midrule
CodeBERT & Clean & 0.13 & 0.18 \\
 & Obfuscated & 0.10 & 0.15 \\
\addlinespace[2pt]
UniXcoder & Clean & 0.81 & 0.83 \\
 & Obfuscated & 0.77 & 0.79 \\
\addlinespace[2pt]
CodeSage-Small & Clean & 0.98 & 0.98 \\
 & Obfuscated & 0.97 & 0.97 \\
\addlinespace[2pt]
CodeRankEmbed & Clean & 0.99 & 0.99 \\
 & Obfuscated & 0.98 & 0.99 \\
\addlinespace[2pt]
Jina v2 Code & Clean & 0.98 & 0.98 \\
 & Obfuscated & 0.96 & 0.96 \\
\addlinespace[2pt]
EmbeddingGemma & Clean & 0.99 & 0.99 \\
 & Obfuscated & 0.98 & 0.98 \\
\bottomrule
\end{tabular*}\par

\vspace{6pt}
{\raggedright\textbf{(b) Absolute nDCG@10}\par}\smallskip
\begin{tabular*}{\linewidth}{@{\extracolsep{\fill}}llrr@{}}
\toprule
Backbone & Condition & Single-positive & MPR-Hybrid \\
\midrule
CodeBERT & Clean & 0.13 & 0.19 \\
 & Obfuscated & 0.11 & 0.16 \\
\addlinespace[2pt]
UniXcoder & Clean & 0.83 & 0.85 \\
 & Obfuscated & 0.80 & 0.81 \\
\addlinespace[2pt]
CodeSage-Small & Clean & 0.98 & 0.98 \\
 & Obfuscated & 0.97 & 0.98 \\
\addlinespace[2pt]
CodeRankEmbed & Clean & 0.99 & 0.99 \\
 & Obfuscated & 0.99 & 0.99 \\
\addlinespace[2pt]
Jina v2 Code & Clean & 0.98 & 0.98 \\
 & Obfuscated & 0.96 & 0.97 \\
\addlinespace[2pt]
EmbeddingGemma & Clean & 0.99 & 0.99 \\
 & Obfuscated & 0.98 & 0.98 \\
\bottomrule
\end{tabular*}\par

\vspace{6pt}
{\raggedright\textbf{(c) Paired differences}\par}\smallskip
\begin{tabular*}{\linewidth}{@{\extracolsep{\fill}}llcc@{}}
\toprule
Backbone & Condition & $\Delta$ MRR@10 [95\% CI] & $\Delta$ nDCG@10 [95\% CI] \\
\midrule
CodeBERT & Clean & $+0.06\;[+0.05,+0.06]$ & $+0.06\;[+0.06,+0.06]$ \\
 & Obfuscated & $+0.05\;[+0.05,+0.06]$ & $+0.05\;[+0.05,+0.06]$ \\
\addlinespace[2pt]
UniXcoder & Clean & $+0.03\;[+0.02,+0.03]$ & $+0.02\;[+0.02,+0.03]$ \\
 & Obfuscated & $+0.01\;[+0.010,+0.02]$ & $+0.01\;[+0.010,+0.02]$ \\
\addlinespace[2pt]
CodeSage-Small & Clean & $+0.003\;[+0.002,+0.005]$ & $+0.003\;[+0.002,+0.004]$ \\
 & Obfuscated & $+0.004\;[+0.003,+0.006]$ & $+0.003\;[+0.002,+0.005]$ \\
\addlinespace[2pt]
CodeRankEmbed & Clean & $+0.004\;[+0.004,+0.005]$ & $+0.004\;[+0.003,+0.004]$ \\
 & Obfuscated & $+0.006\;[+0.005,+0.007]$ & $+0.005\;[+0.004,+0.006]$ \\
\addlinespace[2pt]
Jina v2 Code & Clean & $+0.002\;[+0.001,+0.004]$ & $+0.002\;[+0.001,+0.003]$ \\
 & Obfuscated & $+0.003\;[+0.001,+0.004]$ & $+0.002\;[+0.001,+0.004]$ \\
\addlinespace[2pt]
EmbeddingGemma & Clean & $+\ensuremath{\mathord{<}}0.001\;[-\ensuremath{\mathord{<}}0.001,+\ensuremath{\mathord{<}}0.001]$ & $+\ensuremath{\mathord{<}}0.001\;[-\ensuremath{\mathord{<}}0.001,+\ensuremath{\mathord{<}}0.001]$ \\
 & Obfuscated & $+\ensuremath{\mathord{<}}0.001\;[-\ensuremath{\mathord{<}}0.001,+\ensuremath{\mathord{<}}0.001]$ & $+\ensuremath{\mathord{<}}0.001\;[-\ensuremath{\mathord{<}}0.001,+\ensuremath{\mathord{<}}0.001]$ \\
\bottomrule
\end{tabular*}\par

\end{table}

\section{Documentation-removal diagnostics}
\label{app:documentation-results}

These results extend the CodeSearchNet Python documentation-overlap analysis in Section~\ref{sec:transfer-leakage}.

Table~\ref{tab:stripped} in the main text displays MRR@10 only. The nDCG@10 intervals below support the same confirmed wins for CodeRankEmbed and Jina v2 Code and the same losses for UniXcoder and EmbeddingGemma. Both metrics' intervals include zero for CodeBERT and CodeSage-Small.

\begin{table}[!htbp]
\papertablestyle
\caption{CodeSearchNet Python after documentation removal: MPR-Hybrid minus the single-positive baseline with paired 95\% intervals.}
\label{tab:app-paired-stripped}
\begin{tabular*}{\linewidth}{@{\extracolsep{\fill}}lcc@{}}
\toprule
Backbone & $\Delta$ MRR@10 [95\% CI] & $\Delta$ nDCG@10 [95\% CI] \\
\midrule
CodeBERT & $+0.001\;[-\ensuremath{\mathord{<}}0.001,+0.001]$ & $+0.001\;[-\ensuremath{\mathord{<}}0.001,+0.002]$ \\
UniXcoder & $-0.05\;[-0.05,-0.04]$ & $-0.05\;[-0.05,-0.04]$ \\
CodeSage-Small & $+0.001\;[-0.001,+0.003]$ & $+0.001\;[-\ensuremath{\mathord{<}}0.001,+0.003]$ \\
CodeRankEmbed & $+0.004\;[+0.003,+0.005]$ & $+0.004\;[+0.002,+0.005]$ \\
Jina v2 Code & $+0.003\;[+0.001,+0.004]$ & $+0.003\;[+0.002,+0.004]$ \\
EmbeddingGemma & $-0.001\;[-0.001,-\ensuremath{\mathord{<}}0.001]$ & $-0.001\;[-0.001,-\ensuremath{\mathord{<}}0.001]$ \\
\bottomrule
\end{tabular*}
\end{table}

\section{Additional CodeSearchNet comparisons with frozen encoders}
\label{app:csn-frozen-intervals}

The next two tables compare each transferred adapter with its frozen encoder on the same CodeSearchNet queries and candidates. A difference is the adapter score minus the frozen score. The paired query intervals are exploratory and do not include variation from retraining the adapters.

\begin{table}[!htbp]
\papertablestyle
\caption{CodeSearchNet Java: adapter minus frozen, with paired 95\% query intervals.}
\label{tab:app-csn-frozen-java}
\begin{tabular*}{\linewidth}{@{\extracolsep{\fill}}llcc@{}}
\toprule
Backbone & Adapter & $\Delta$ MRR@10 [95\% CI] & $\Delta$ nDCG@10 [95\% CI] \\
\midrule
CodeBERT & Single-positive & $-\ensuremath{\mathord{<}}0.001\;[-0.001,-\ensuremath{\mathord{<}}0.001]$ & $-0.001\;[-0.001,-\ensuremath{\mathord{<}}0.001]$ \\
 & MPR-Hybrid & $-0.002\;[-0.003,-0.002]$ & $-0.003\;[-0.004,-0.002]$ \\
UniXcoder & Single-positive & $-0.02\;[-0.02,-0.01]$ & $-0.02\;[-0.02,-0.02]$ \\
 & MPR-Hybrid & $-0.02\;[-0.02,-0.01]$ & $-0.02\;[-0.02,-0.01]$ \\
CodeSage-Small & Single-positive & $-0.002\;[-0.005,-\ensuremath{\mathord{<}}0.001]$ & $-0.002\;[-0.004,-0.001]$ \\
 & MPR-Hybrid & $+\ensuremath{\mathord{<}}0.001\;[-\ensuremath{\mathord{<}}0.001,+\ensuremath{\mathord{<}}0.001]$ & $-\ensuremath{\mathord{<}}0.001\;[-\ensuremath{\mathord{<}}0.001,+\ensuremath{\mathord{<}}0.001]$ \\
CodeRankEmbed & Single-positive & $-0.03\;[-0.03,-0.03]$ & $-0.03\;[-0.03,-0.02]$ \\
 & MPR-Hybrid & $-\ensuremath{\mathord{<}}0.001\;[-\ensuremath{\mathord{<}}0.001,+\ensuremath{\mathord{<}}0.001]$ & $-\ensuremath{\mathord{<}}0.001\;[-\ensuremath{\mathord{<}}0.001,+\ensuremath{\mathord{<}}0.001]$ \\
Jina v2 Code & Single-positive & $-0.02\;[-0.02,-0.02]$ & $-0.02\;[-0.02,-0.01]$ \\
 & MPR-Hybrid & $-0.004\;[-0.006,-0.003]$ & $-0.004\;[-0.005,-0.003]$ \\
EmbeddingGemma & Single-positive & $+0.001\;[+\ensuremath{\mathord{<}}0.001,+0.002]$ & $+0.001\;[+\ensuremath{\mathord{<}}0.001,+0.001]$ \\
 & MPR-Hybrid & $-0.001\;[-0.001,-\ensuremath{\mathord{<}}0.001]$ & $-0.001\;[-0.001,-\ensuremath{\mathord{<}}0.001]$ \\
\bottomrule
\end{tabular*}
\end{table}

\begin{table}[!htbp]
\papertablestyle
\caption{CodeSearchNet Python: adapter minus frozen, with paired 95\% query intervals.}
\label{tab:app-csn-frozen-py}
\begin{tabular*}{\linewidth}{@{\extracolsep{\fill}}llcc@{}}
\toprule
Backbone & Adapter & $\Delta$ MRR@10 [95\% CI] & $\Delta$ nDCG@10 [95\% CI] \\
\midrule
CodeBERT & Single-positive & $-0.04\;[-0.04,-0.03]$ & $-0.04\;[-0.04,-0.04]$ \\
 & MPR-Hybrid & $+0.02\;[+0.02,+0.02]$ & $+0.02\;[+0.02,+0.02]$ \\
UniXcoder & Single-positive & $-0.007\;[-0.01,-0.004]$ & $-0.008\;[-0.01,-0.006]$ \\
 & MPR-Hybrid & $+0.02\;[+0.01,+0.02]$ & $+0.01\;[+0.01,+0.02]$ \\
CodeSage-Small & Single-positive & $-0.005\;[-0.006,-0.003]$ & $-0.004\;[-0.005,-0.003]$ \\
 & MPR-Hybrid & $-\ensuremath{\mathord{<}}0.001\;[-\ensuremath{\mathord{<}}0.001,-\ensuremath{\mathord{<}}0.001]$ & $-\ensuremath{\mathord{<}}0.001\;[-\ensuremath{\mathord{<}}0.001,-\ensuremath{\mathord{<}}0.001]$ \\
CodeRankEmbed & Single-positive & $-0.006\;[-0.007,-0.005]$ & $-0.005\;[-0.006,-0.004]$ \\
 & MPR-Hybrid & $-\ensuremath{\mathord{<}}0.001\;[-\ensuremath{\mathord{<}}0.001,+\ensuremath{\mathord{<}}0.001]$ & $-\ensuremath{\mathord{<}}0.001\;[-\ensuremath{\mathord{<}}0.001,+\ensuremath{\mathord{<}}0.001]$ \\
Jina v2 Code & Single-positive & $-0.003\;[-0.003,-0.002]$ & $-0.002\;[-0.003,-0.002]$ \\
 & MPR-Hybrid & $-\ensuremath{\mathord{<}}0.001\;[-0.001,+\ensuremath{\mathord{<}}0.001]$ & $-\ensuremath{\mathord{<}}0.001\;[-0.001,+\ensuremath{\mathord{<}}0.001]$ \\
EmbeddingGemma & Single-positive & $-\ensuremath{\mathord{<}}0.001\;[-\ensuremath{\mathord{<}}0.001,+\ensuremath{\mathord{<}}0.001]$ & $-\ensuremath{\mathord{<}}0.001\;[-\ensuremath{\mathord{<}}0.001,+\ensuremath{\mathord{<}}0.001]$ \\
 & MPR-Hybrid & $+\ensuremath{\mathord{<}}0.001\;[-\ensuremath{\mathord{<}}0.001,+\ensuremath{\mathord{<}}0.001]$ & $+\ensuremath{\mathord{<}}0.001\;[-\ensuremath{\mathord{<}}0.001,+\ensuremath{\mathord{<}}0.001]$ \\
\bottomrule
\end{tabular*}
\end{table}

\end{document}